# Educational Inequalities in Later-Life Social Participation: Domain- and Place-Specific Patterns in Türkiye

Nur Elçin Badırgalı [1] and Oktay Karakuş [2,*]

*[1] Istanbul University-Cerrahpasa, Faculty of Health Sciences, Department of Gerontology, Bakirkoy Campus, 34147 Bakirkoy / Istanbul, Turkey; nurelcin.boyacioglu@iuc.edu.tr*

*[2] Department of Computer Science and Informatics, Cardiff University, Cardiff CF24 4AG, United Kingdom; karakuso@cardiff.ac.uk*

Correspondence: karakuso@cardiff.ac.uk

## Abstract

Educational inequalities in later-life social participation may differ across activities and places, yet participation is often treated as a single construct. Using the cross-sectional Türkiye Older Persons Profile Survey 2023 (TYPA 2023), we analyzed 11,657 adults aged $\geq 65$ years. Survey-weighted standardized probabilities of weekly neighbor contact and cultural/leisure participation were estimated by education level, and four prespecified tests were Holm-adjusted. The adjusted gap between the highest and lowest education levels was $+41.6$ percentage points (pp; approximate 95% confidence interval 38.3–44.9) for cultural/leisure participation but $-6.6$ pp ($-10.0$ to $-3.2$) for neighbor contact, a difference of $+48.2$ pp (43.6–52.8). Evidence that these gaps differed by sex was inconclusive (both adjusted $p = 0.0513$). In post hoc analyses, education gaps ranged from $+33.2$ pp at the seaside and $+30.6$ pp in parks to $-8.7$ pp in village squares, contrasts obscured by composite outdoor-use indicators. The cultural/leisure gap remained large in all macro-regions. These associations do not establish causes, but they show that the direction and size of educational inequality vary with the form and setting of participation. For gerontological social work, assessing participation domains and settings separately may help identify where older adults’ participation in community life is most unequal.

## 1. Introduction

Social participation is an important dimension of later life, but the opportunities it encompasses are neither uniform nor equally distributed. Maintaining contact with neighbors, participating in community organizations and engaging in cultural or leisure activities involve different social relationships, practical demands and resources. These distinctions matter for healthy aging. The World Health Organization identifies the ability to maintain relationships and contribute to society as part of the functional ability that supports well-being in older age (World Health Organization, n.d., 2015). Social participation, broadly understood as engagement in activities that involve interaction with others (Levasseur et al., 2010), has been associated with quality of life, active aging and successful aging (Douglas et al., 2017; Levasseur et al., 2022). However, associations with mental health and well-being vary across activities (Croezen et al., 2015), are partly explained by socioeconomic circumstances (Fancourt & Steptoe, 2019) and, in a Swiss panel of adults aged 60 and over, largely attenuated once stable individual characteristics were controlled (Dawson-Townsend, 2019). Understanding inequalities in participation therefore requires attention not only to whether older adults participate, but also to the forms that participation takes.

The distinction between participation domains is particularly important when examining socioeconomic inequality. Informal contact with neighbors, friends or relatives may be sustained through proximity and established social routines, whereas organized activities, cultural attendance and leisure outings can depend more heavily on financial resources, mobility and access to suitable facilities. Participation is shaped by demographic, socioeconomic, individual, environmental and social-network circumstances (Townsend et al., 2021), and its forms differ in the resources and levels of involvement they require (Bukov et al., 2002; Levasseur et al., 2010). Empirical research accordingly distinguishes informal sociability from formal, organized and leisure participation (Broese van Groenou & Deeg, 2010; Gesthuizen et al., 2008; Jivraj et al., 2016). In Switzerland, Baeriswyl and Oris identified comparatively widespread “democratic” practices, including family visits, alongside more socially stratified “elitist” activities involving associational engagement and broader social participation (Baeriswyl & Oris, 2023). In Türkiye, neighbor contact is common and largely proximity-based (Aile ve Toplum Hizmetleri Genel Müdürlüğü, 2019), while eating out, holidays and cultural outings may involve greater expenditure, travel and access to venues. These activities measure participation rather than loneliness or social isolation; social connectedness has several dimensions, which can show divergent age patterns in later life (Cornwell et al., 2008). Treating participation as a single outcome may consequently conceal educational inequalities that differ in magnitude or even direction across domains (Broese van Groenou & Deeg, 2010; Gesthuizen et al., 2008).

Education provides a particularly informative perspective on these differences because it reflects opportunities and resources accumulated across the life course. Theories of cumulative advantage describe how early inequalities can be reinforced through subsequent differences in occupation, income, health and social circumstances (Dannefer, 2003; Ferraro & Shippee, 2009). Resource theories of formal participation emphasize the human, social and cultural capital associated with educational attainment (Hank & Stuck, 2008; Wilson & Musick, 1997), while research on cultural consumption identifies education and social status as important correlates of cultural engagement (Chan & Goldthorpe, 2005; Notten et al., 2015). Evidence from the United States, the Netherlands, Switzerland, Ireland, England and Brazil consistently identifies greater cultural, organizational or leisure participation among more educated older adults (Baeriswyl & Oris, 2023; Broese van Groenou & Deeg, 2010; Cornwell et al., 2008; Scherger et al., 2011; Sousa et al., 2021; Timonen et al., 2011). These findings suggest that education-associated advantages may be especially pronounced in activities requiring resources acquired or maintained beyond the immediate neighborhood.

Whether the same pattern extends to everyday neighbor contact is less clear. One account emphasizes the local orientation of social relationships among people with fewer socioeconomic resources, potentially producing weak or inverse educational gradients in neighborhood sociability (Gesthuizen et al., 2008; Kalmijn, 2024). Campbell and Lee, for example, found that lower-status residents had smaller neighborhood networks but more frequent contact, a pattern they related to greater need (Campbell & Lee, 1992). An alternative account emphasizes the accumulation rather than substitution of social ties: people with greater socioeconomic resources may maintain both local and more geographically dispersed relationships. Evidence from a French survey spanning the adult population supports this broader accumulation of local and non-local ties, although some compensatory patterns were also observed (Cayouette-Remblière & Charmes, 2024). These explanations generate different expectations for neighbor contact. More importantly, they raise the possibility that education is associated with substantial advantages in cultural and leisure participation without producing a comparable advantage in routine neighborhood interaction. Directly comparing these domains can therefore reveal a dimension of inequality that separate analyses cannot establish as clearly.

Educational gradients may also differ between women and men, although neither theory nor existing evidence establishes a consistent direction. Resource substitution theory proposes that education may be more strongly associated with outcomes among individuals with fewer alternative resources, whereas resource multiplication anticipates stronger associations among those already advantaged (Ross & Mirowsky, 2006). Evidence from health research illustrates that educational gradients can differ by sex and outcome (Ross et al., 2012). Social participation is likewise gendered:

men have often been more represented in formal and associational activities, while women have maintained greater involvement in informal sociability, although cultural participation does not always follow this division (Baeriswyl & Oris, 2023; Broese van Groenou & Deeg, 2010; Scherger et al., 2011). Formal examinations of sex differences in educational gradients remain limited and yield mixed results. A multigroup analysis of Chinese national data found no sex difference (Zhong & Cheng, 2022), whereas research involving 750 adults aged 60–95 years in İzmir and three Aegean towns identified a stronger education–activity association among women in the smaller towns (Çengelci Özekes, 2014). A United States conference report also suggested stronger socioeconomic associations among women (Vogelsang & Moorman, 2025). These findings warrant further investigation rather than a directional prediction. In Türkiye, interpretation must additionally consider historical inequalities in schooling: when educational attainment was substantially less common among women, equivalent qualifications may represent different positions within the educational distributions of women and men.

The environments in which participation occurs provide a further dimension of inequality. Environmental gerontology emphasizes the relationship between individual capacities and the demands and opportunities of surrounding environments. Person–environment perspectives consider how competence and environmental demands jointly shape independence and well-being, while life-space approaches examine movement from the home and immediate neighborhood into the wider community (Webber et al., 2010). Access to these environments may depend on mobility, transport, proximity to facilities and neighborhood safety (Levasseur et al., 2015). In English national data, older age, socioeconomic disadvantage and long-term illness or disability were associated with less frequent visits to natural environments (Boyd et al., 2018). Yet the social significance of a setting cannot be inferred from its physical characteristics alone. Qualitative research in East London identified streets and markets, as well as green spaces, as important elements of everyday life, while also showing that sharing a public space does not necessarily entail social interaction (Dines et al., 2006). Examining specific places can therefore complement activity-based measures by identifying where older adults spend time outside the home, without assuming that presence in a setting constitutes social participation of a particular kind.

This distinction is especially relevant in Türkiye, where research has documented gendered and locally embedded patterns of sociability. Older men’s activities have frequently been associated with coffeehouses (*kahvehane*) and community associations (Aile ve Toplum Hizmetleri Genel Müdürlüğü, 2019) and with mosques (Doğanay, 2025), whereas women’s social relationships have often been organized more closely around neighbors (Aile ve Toplum Hizmetleri Genel Müdürlüğü, 2019), relatives (Doğanay, 2025) and domestic settings (Sever, 2021). In a south-eastern district town, observations identified mosques, coffeehouses and squares as prominent settings for men’s social encounters, while women more often interacted in homes, side streets and doorways (Kanbir, 2026). Research among Turkish-speaking adults aged 50 years and over in London similarly identified places of worship, associations, shops and family networks as important elements of social life, with gender and perceived safety influencing women’s activities outside the home (Yazdanpanahi & Woolrych, 2023). Although these studies concern different populations and settings, they illustrate why places should not be treated as interchangeable opportunities for participation. Their use may reflect overlapping influences of social norms, accessibility, local infrastructure and established routines.

Existing quantitative evidence from Türkiye also points toward contrasting socioeconomic patterns across participation domains. The 2016 Family Structure Survey reported fewer neighbor visits but more dining out, cinema attendance and holidays among higher-status households (Aile ve Toplum Hizmetleri Genel Müdürlüğü, 2019). Among adults aged 65 years and over in the 2022 European Union Statistics on Income and Living Conditions data, cultural or sporting participation during the preceding 12 months increased from 1.8% among those with at most lower-secondary education to 19.6% among tertiary graduates, whereas weekly contact with family or friends showed no corresponding increase (Eurostat, 2026a, 2026b). Other Turkish studies have documented substantial socioeconomic differences in cultural participation (Arun, 2017), limited variation in satisfaction with neighbor relations (Görgün Baran et al., 2007) and low levels of civic engagement (Beşe Canpolat & Taştı, 2022). Together, these findings suggest that socioeconomic inequalities are unlikely to be uniform across activities. Nevertheless, much of the available evidence is descriptive, geographically restricted or based on populations extending beyond older adulthood. Some studies also combine education with other socioeconomic characteristics or group adults with no literacy together with substantially more educated respondents. Such approaches limit the ability to identify education-specific differences within cohorts whose schooling opportunities were highly unequal.

The Türkiye Older Persons Profile Survey 2023 (TYPA 2023), conducted by the Turkish Statistical Institute (TÜİK), offers an opportunity to address these limitations using nationally representative data on adults aged 65 years and over. The official report describes participation by age and sex and neighbor contact by region, but does not report the corresponding educational or income gradients (Turkish Statistical Institute, 2024a). Research using the microdata has primarily examined health-related outcomes (Arayici et al., 2026; Çebi Karaaslan, Diğer, et al., 2026; Kurç, 2026; Varol, 2026), with participation sometimes included as a correlate or predictor (Aydemir, 2025; Çebi Karaaslan, Bayar, et al., 2026). Among studies directly addressing participation, Aydemir examined regional disparities in later-life well-being among adults aged 50 years and over, reporting unweighted bivariate associations involving marital status, living arrangements and a composite participation measure incorporating cinema attendance, park use, non-governmental organization membership and volunteering (Aydemir, 2025). Educational differences were not examined. Topal and colleagues subsequently identified a steep educational gradient in volunteering among self-responding adults aged 65 years and over (Topal et al., 2026). Although TYPA permits estimation across Türkiye’s 12 level-1 regions of the Nomenclature of Territorial Units for Statistics (NUTS-1) (Turkish Statistical Institute, 2024b), the studies identified have not established how educational gradients compare between informal contact and cultural/leisure participation, or how these inequalities relate to geographical patterns of participation.

Addressing this gap requires a comparison that is meaningful across outcomes rather than simply reporting education coefficients from separate models. Previous studies have often compared odds ratios or prevalence ratios across participation domains (Broese van Groenou & Deeg, 2010; Sousa et al., 2021). However, differences in odds ratios across outcomes or population groups can be difficult to interpret because of unobserved heterogeneity and differences in outcome distributions (Breen et al., 2018; Mood, 2010). Population-standardized predicted probabilities provide a common basis for comparing outcomes observed in the same respondents (Mize et al., 2019; Muller & MacLehose, 2014). Expressing educational gradients as absolute percentage-point differences makes their magnitude directly interpretable and permits formal estimation of the difference between domain-specific gaps. This approach complements relative measures of inequality (Mackenbach & Kunst, 1997) and the emphasis on additive contrasts when assessing the public-health relevance of interactions (Knol & VanderWeele, 2012). It is particularly useful in the Turkish context, where educational attainment varies markedly across older cohorts and between women and men. In addition to the principal domain comparison, analyses of individual places can examine whether composite indicators conceal differences in the direction or magnitude of educational gradients, although such exploratory comparisons require separate interpretation.

These distinctions also matter for gerontological social work. Social workers assess older adults’ social connections, identify barriers to participation and link people with community resources, often within community-based and age-friendly services that aim to promote social inclusion. If participation is treated as a single construct, frequent informal contact may conceal exclusion from activities that require greater resources. Services located in particular settings may also reach some groups of older adults more readily than others. Evidence on which forms and settings of participation are unequally distributed can therefore help practitioners and local services to consider where participation barriers may lie and to plan community engagement accordingly.

Against this background, the present study examines educational inequalities in social participation among adults aged 65 years and over in Türkiye using TYPA 2023. Its principal contribution is a direct, population-standardized comparison of education-associated gaps in cultural/leisure participation and weekly neighbor contact, accompanied by prespecified tests of whether these gaps differ by sex. Three hypotheses were established before examining associations between education and the participation outcomes:

**H1.** Higher educational attainment is associated with a greater probability of cultural/leisure participation. This hypothesis evaluates whether the established educational gradient is also observed in the present national population.

**H2.** The absolute education-associated gap is larger for cultural/leisure participation than for weekly neighbor contact. This is the central domain comparison; the magnitude and direction of the neighbor-contact gradient also inform the competing localist and cumulative-resource explanations.

**H3.** The education-associated participation gap differs between women and men. This non-directional hypothesis is tested separately for cultural/leisure participation and weekly neighbor contact.

The study additionally describes age and income profiles, recognizing evidence that informal and formal participation can follow different age-related patterns (Ang, 2019). Repeated cross-sectional surveys in Sweden have documented increases in participation among adults aged 77 years and over between 2002 and 2021, with changes in functional ability and education statistically accounting for much of the increase (Augustsson et al., 2025). Rather than relying exclusively on broad income categories, as in some previous research (Feng et al., 2020), flexible specifications allow nonlinear age and income associations to be examined descriptively. Additional outcomes include organized civic participation, use of worship-site courtyards, and attendance at cultural venues. Post hoc exploratory analyses investigate individual outdoor and community settings, composite place-use measures and regional variation in participation and educational gradients. These extensions provide a broader description of where inequalities are observed, while the cross-sectional design precludes causal conclusions about their origins.

## 2. Materials and Methods

### *2.1. Study Design, Data Source and Linkage*

We conducted a secondary analysis of the Türkiye Older Persons Profile Survey 2023 (TYPA 2023), a cross-sectional household survey undertaken by the Turkish Statistical Institute (TÜİK) in collaboration with the Ministry of Family and Social Services (Turkish Statistical Institute, 2024a, 2024b). The survey covered households containing at least one person aged 50 years or older and excluded institutional residents. Its two-stage sampling design selected 2264 blocks with probability proportional to size, followed by 10 addresses per block through systematic random sampling. Interviews were conducted in person or by telephone between 23 October and 18 December 2023; interview mode was not identified in the released microdata. Individual survey weights incorporated design weighting, non-response adjustment, calibration and trimming, supporting estimation at the national level and across the 12 NUTS-1 regions (Turkish Statistical Institute, 2024b). Individual records were linked to household income and roster information using household identifiers. Reporting followed the Strengthening the Reporting of Observational Studies in Epidemiology (STROBE) guidelines (von Elm et al., 2007).

### ***2.2. Study Population***

The survey included 29,785 respondents aged 50 years or older from 18,871 households. All 11,657 respondents aged 65 years or older, representing 8754 households, were included in the analytic population. Data were complete for all prespecified model variables. Proxy interviews ($n = 1309$) were retained to avoid selectively excluding older respondents who had lower educational attainment or experienced functional limitations. Analyses treated respondents aged 65 years or older as a domain of the full survey design.

### ***2.3. Participation Outcomes and Place Categories***

Participation outcomes were defined according to the TYPA questionnaire, with their constituent items, reference periods, analysis populations and analytical status detailed in Table 1. Domains were analyzed separately rather than combined into a single participation index.

*Weekly neighbor contact* was defined as meeting neighbors at least once per week, consistent with thresholds used in previous research (Cornwell et al., 2008; Dawson-Townsend, 2019). This measure captures the frequency of informal contact, not social isolation, loneliness or the perceived quality of relationships.

*Cultural/leisure participation* was defined as engagement in at least one of four activities: eating out during the preceding six months, or attending the cinema or theater, visiting a museum or archaeological site, or taking a holiday during the preceding 12 months (Turkish Statistical Institute, 2024b). The indicator was formative (Bollen & Lennox, 1991; Diamantopoulos & Winklhofer, 2001): it combined distinct activities without assuming that they reflected a common latent characteristic or imposed equivalent resource demands. Similar composite approaches have been used in European research (Galenkamp et al., 2016). Individual components were also examined, and a prespecified sensitivity analysis excluded holidays because the survey did not define the term.

*Organized civic participation*, a prespecified supplementary outcome, combined current membership of a civil-society organization (CSO) with past or current volunteering. The volunteering item did not specify a reference period. This measure extended previous TYPA research examining volunteering separately (Topal et al., 2026).

*Worship-site courtyard or garden use* was introduced as an exploratory outcome before outcome modeling. The questionnaire recorded use of this open space without specifying frequency or a reference period; it did not measure worship, religious practice or social interaction. The 665 responses classified as “not applicable” were excluded from the primary analysis ($n = 10{,}992$). These responses were more frequent among the oldest participants, proxy respondents and individuals unable to leave home without assistance. A sensitivity analysis treated “not applicable” as non-use.

*Cultural-venue participation* combined cinema or theater attendance with visits to museums or archaeological sites. Under the prespecified sparse-component reporting rule, fewer than 10 events in any education-by-sex cell restricted this outcome to descriptive weighted prevalence estimates.

Post hoc analyses examined the seven other individual open-area items (the courtyard item was analyzed as the prespecified exploratory outcome), excluding “not applicable” responses from the relevant item-specific analysis populations. Nation gardens (*millet bahçeleri*) were treated as public green spaces (Kaştaş Uzun & Şenol, 2020), whereas private gardens referred to those belonging to the respondent’s building or residence. Individual places remained analytically distinct even when grouped conceptually for interpretation.

Four composite indicators were constructed to examine the consequences of combining places: use of any of seven outdoor settings; the same composite excluding worship-site courtyards; the same composite excluding private gardens; and use of public open or community spaces, excluding private gardens while incorporating markets and fairs (Table 1). A broader urban/cultural indicator combined cultural venues with markets or fairs. The questionnaire did not include forests, lakes or rivers, highland pastures, concerts or festivals, coffeehouses, or senior centers.

The resulting measures differed in their activities and reference periods. Moreover, place-use items recorded whether a setting was used, without establishing visit frequency, distance traveled or the social content of visits. These distinctions were retained in interpreting comparisons across domains and settings.

**Table 1.** Participation outcomes, place categories and composites: definitions and analytical status (TYPA 2023).

| Domain | Status | TYPA 2023 item(s) (reference period) | Coding (1 vs. 0) | Analysis base |
| --- | --- | --- | --- | --- |
| Weekly neighbor contact | Confirmatory: H2 comparator; H3 sex modification | F161 frequency of meeting neighbors | Daily, a few days a week or weekly vs. less often or never | All respondents |
| Cultural/leisure participation | Confirmatory: H1 gap; H2 domain contrast; H3 sex modification | F150 restaurant/lokanta (6 m); F145 cinema/theater, F146 museum/archaeological site, F147 holiday (12 m) | Any of the four vs. none | All respondents |
| Cultural/leisure components; version without holiday | Interpretive; sensitivity | As above | Each component separately; any of the three non-holiday items | All respondents |
| Organized civic participation | Supplementary (prespecified; no test) | F156 CSO membership (current); F157 volunteering (past or current; no reference period) | Either vs. neither (components descriptive) | All respondents |
| Worship-site courtyard/garden use | Exploratory (prespecified; estimates only) | F115_5 courtyard or garden of a place of worship | Yes vs. no; “not applicable” excluded (coded 0 in a sensitivity analysis) | Item applicable (n = 10,992) |
| Cultural-venue participation | Descriptive only (component rule) | F145 cinema/theater; F146 museum (12 m) | Either vs. neither | All respondents |
| All outdoor places (original composite) | Post hoc exploratory | F115_1–7 | Any “yes” vs. all applicable “no” | ≥1 item applicable |
| Outdoor places without worship-site courtyard (original composite) | Post hoc exploratory | F115_1–4, 6, 7 | As above | ≥1 item applicable |
| All outdoor places without private garden | Post hoc exploratory | F115_1–3, 5–7 | As above | ≥1 item applicable |
| Public open/community space | Post hoc exploratory | F115_1–3, 5–8 (private garden excluded) | As above | ≥1 item applicable |
| Individual place items | Post hoc exploratory (also by region) | F115_1 parks; F115_2 picnic areas; F115_3 nation gardens; F115_4 private garden (own building or residence); F115_6 seaside/coast; F115_7 village square; F115_8 market/fair/exhibition areas | Yes vs. no; “not applicable” excluded | Item applicable |

Item codes refer to the TYPA 2023 individual questionnaire. 6 m and 12 m, past 6 and 12 months; place items (F115) record habitual use without a recall period. “Not applicable” is never coded as non-use in the primary definitions. Composites: 1 if any item is “yes”, 0 if every applicable item is “no”. The private garden (F115_4) is kept separate from public and community places. CSO, civil-society organization.

### *2.4. Education, Sex, Age and Other Covariates*

Educational attainment was classified into four levels: L1, no completed schooling and unable to read or write (reference); L2, no completed schooling but literate; L3, completed primary education; and L4, lower-secondary education or higher. Separating literacy status among respondents without formal schooling was particularly important for this cohort. Education was interpreted as a marker of early-life opportunity and broader life-course socioeconomic position.

Sex was recorded as female or male. The term “gender” was used when discussing socially patterned differences, consistent with the Sex and Gender Equity in Research (SAGER) guidelines (Heidari et al., 2016). Age was truncated at 95 years and modeled using a restricted cubic spline with four knots (Harrell, 2015), implemented through an equivalent natural cubic spline. Knot locations were prespecified at the survey-weighted 5th, 35th, 65th and 95th percentiles, corresponding to 65, 69, 75 and 87 years.

Monthly household income was equivalized using the modified Organisation for Economic Co-operation and Development (OECD) scale (Eurostat, n.d.). Because all values were positive, income was log-transformed and modeled using a spline with knots at the corresponding weighted percentiles: 3067, 6200, 10,000 and 21,360 Turkish lira (TL). Income was considered both an indicator of economic access and a potential consequence of educational attainment. It was therefore included only in further-adjusted models rather than the core specification (Section 2.6).

The most extensively adjusted specification additionally included dependence in any of the six Katz activities of daily living (ADL) (Katz et al., 1963), severe difficulty in seeing, hearing, walking or climbing steps, and remembering or concentrating, together with proxy interview status. Severe difficulty corresponded to responses of “a lot of difficulty” or “cannot do at all”. Functional measures were based on the Washington Group Short Set (Madans et al., 2011), although the TYPA cognition item used broader wording (Turkish Statistical Institute, 2024b). Transport, shopping and ability to leave home without assistance were not included as covariates because of their close conceptual overlap with participation outside the home.

### *2.5. Geographic Classification*

Geographic information was available for the 12 NUTS-1 regions, but not for urban or rural residence, province or settlement type. NUTS-1 region was included in the core models to account for regional differences in educational composition and participation opportunities. Because region of residence in later life may itself be associated with educational attainment, crude education gaps were also reported.

For descriptive comparisons, the 12 regions were grouped into four investigator-defined macro-regions: West (TR1–TR4), Central–South (TR5–TR7), Black Sea (TR8–TR9) and East (TRA–TRC) (Table 2). These groupings were neither official TÜİK geographical classifications nor survey sampling strata (Turkish Statistical Institute, 2024b).

### *2.6. Statistical Models and Standardization*

Survey-weighted logistic regression models were fitted separately for each outcome. The core specification included education, sex, a spline function of age and NUTS-1 region. This specification provided the estimates for H1 and H2. Education-by-sex interaction terms were added to evaluate H3. Further-adjusted models sequentially incorporated the income spline and then ADL dependence, four functional difficulties and proxy interview status. Organized civic participation was analyzed using the prespecified parsimonious model containing education, sex and linear age. Worship-site courtyard use was examined using the core and education-by-sex interaction specifications. For courtyard use, prespecified sex-stratified models were fitted separately for women and men, using the core covariates other than sex, to estimate sex-specific educational profiles and age curves. Other place-specific models included the core covariates and were fitted within the applicable response population. Changes in estimates following additional adjustment were interpreted descriptively, without attributing them to causal pathways or mediation.

Marginal standardization (Muller & MacLehose, 2014) was used to express education-associated inequalities as differences in predicted probabilities. For outcome $Y$ and education level $k$, the standardized probability was

$$\mu_Y(k) = \frac{\sum_{i \in S} w_i \, \hat{p}_i(\text{edu} = k)}{\sum_{i \in S} w_i}, \qquad (1)$$

where $S$ denotes the standardization population, $w_i$ is respondent $i$’s survey weight and $\hat{p}_i(\text{edu} = k)$ is the model-predicted probability obtained by setting education to level $k$ while retaining the respondent’s observed values for other covariates. The education-associated gap was defined as

$$\text{Gap}_Y = \mu_Y(\text{L4}) - \mu_Y(\text{L1}),$$

and reported in percentage points (pp).

For sex-specific comparisons, both education and sex were set to specified values for every respondent:

$$\mu_Y(k, s) = \frac{\sum_{i \in S} w_i \, \hat{p}_i(\text{edu} = k, \text{sex} = s)}{\sum_{i \in S} w_i}. \qquad (2)$$

This procedure standardized predictions for women and men to a common age and regional distribution. Sex-specific education gaps were calculated as

$$\text{Gap}_Y(s) = \mu_Y(\text{L4}, s) - \mu_Y(\text{L1}, s).$$

The principal cross-domain contrast (H2) and sex differences in education gaps (H3) were defined as

$$\begin{aligned} \Delta &= \text{Gap}_{\text{CL}} - \text{Gap}_{\text{NC}}, \\ \text{DiD}_Y &= \text{Gap}_Y(\text{women}) - \text{Gap}_Y(\text{men}), \end{aligned} \qquad (3)$$

where CL denotes cultural/leisure participation, and NC denotes weekly neighbor contact. The contrast $\Delta$ compares the absolute education-associated gaps between outcomes, while the difference-in-differences, $\text{DiD}_Y$, compares these gaps between women and men (Knol & VanderWeele, 2012). Because both contrasts are based on standardized probabilities, they permit comparisons across outcomes and groups without directly comparing logistic regression coefficients (Breen et al., 2018; Mize et al., 2019; Mood, 2010).

The standardization population comprised all 11,657 respondents aged 65 years or older for neighbor contact, cultural/leisure participation and civic participation. Prespecified courtyard analyses used the applicable population of 10,992 respondents, with sex set to the relevant category for sex-specific estimates from the pooled interaction model. Each sex-stratified courtyard model was instead standardized over the applicable respondents of its own sex. Post hoc place-specific models were fitted within each applicable response population but standardized to all respondents aged 65 years or older, including those who had answered “not applicable” for the corresponding place.

Regional standardized probabilities were obtained from the fitted core model by setting each respondent’s region to $r$ while retaining observed education, sex and age:

$$\overline{p}_Y(r) = \frac{\sum_{i \in U} w_i \, \hat{p}_i(\text{region} = r)}{\sum_{i \in U} w_i},$$

where $U$ includes all respondents aged 65 years or older. These estimates use a common national covariate distribution and assume no education-by-region interaction on the logit scale.

Macro-regional analyses instead introduced nine education-by-macro-region interaction terms, with macro-region main effects absorbed by the NUTS-1 region indicators. For macro-region $m$, the standardized probability at education level $k$ was

$$P_m(k) = \sum_{r \in m} \pi_{r|m} \left[ \frac{\sum_{i \in U} w_i \, \hat{p}_i(\text{edu} = k, \text{region} = r)}{\sum_{i \in U} w_i} \right], \qquad (4)$$

where $\pi_{r|m}$ is region $r$’s survey-weighted population share within macro-region $m$. This approach preserves each macro-region’s constituent regional distribution while applying a common national age–sex distribution. Macro-regional education gaps were calculated as $P_m(\text{L4}) - P_m(\text{L1})$. Standardization to each macro-region’s own population was examined as a sensitivity analysis.

Macro-regional models covered neighbor contact, cultural/leisure participation, courtyard use and public open/community-space use; other participation domains were too sparse for this analysis.

### ***2.7. Confirmatory Tests and Multiple Testing***

Four prespecified confirmatory tests evaluated the cultural/leisure education gap (H1), the cross-domain contrast $\Delta$ (H2), and the sex differences in education gaps for neighbor contact and cultural/leisure participation ($\mathrm{DiD}_{\mathrm{NC}}$ and $\mathrm{DiD}_{\mathrm{CL}}$; H3). Two-sided tests used the statistic

$$z = \frac{\hat{\theta}}{\mathrm{SE}_{\mathrm{boot}}(\hat{\theta})},$$

where $\hat{\theta}$ denotes the estimated contrast and $\mathrm{SE}_{\mathrm{boot}}$ its bootstrap standard error. The Holm procedure (Holm, 1979) controlled the familywise error rate at 0.05 across the four tests under the primary variance specification (Section 2.8). Support for H1 and H2 additionally required positive estimates. H2 was evaluated on the absolute probability scale.

Relative-scale contrasts and three-degree-of-freedom joint tests of sex modification on additive and multiplicative scales were supplementary. A Holm-adjusted $p \geq 0.05$ was interpreted as insufficient evidence of a difference, not as evidence of equivalence.

Prespecified evidence grading classified supported findings as robust when their direction and exclusion of zero by the 95% confidence interval (CI) persisted under alternative clustering and, for H1, H2 and cultural/leisure H3, after excluding holidays. Findings were qualified when an interval included zero without a reversal in direction, and fragile when the estimated direction reversed. A finding was classified as not supported when the primary Holm-adjusted $p \geq 0.05$. Sensitivity analyses could qualify, but not upgrade, the primary confirmatory decision. Except for the supplementary joint tests, non-confirmatory analyses were reported using estimates and intervals rather than formal hypothesis tests.

### ***2.8. Survey Design and Uncertainty***

Official sampling-unit and stratum identifiers were not available in the released microdata. Primary inference therefore used household-level clustering without stratification and a rescaling (sub)bootstrap (Rao & Wu, 1988). A total of $B = 1000$ replicates were drawn from the full survey sample aged 50 years or older. Common bootstrap replicates were used across outcomes, models, sexes and participation domains, preserving the covariance required to estimate uncertainty for $\Delta$ and $\mathrm{DiD}_Y$. Wald confidence intervals were calculated as

$$\hat{\theta} \pm 1.96\,\mathrm{SE}_{\mathrm{boot}}(\hat{\theta}).$$

Split-replicate checks indicated that Monte Carlo error remained below the prespecified threshold of 5% of the standard error for each confirmatory contrast.

An alternative variance specification used 2263 groups reconstructed from household identifiers, each containing no more than 10 households within a single NUTS-1 region. These groups resembled the 2264 first-stage blocks described in the official survey documentation (Turkish Statistical Institute, 2024b), but their correspondence to actual sampling units could not be verified. Household clustering therefore remained the primary specification. Neither approach fully reproduced the official survey design because strata were unavailable and bootstrap replicates were not recalibrated. Agreement between alternative specifications does not establish design validity (West et al., 2016); all reported confidence intervals should consequently be regarded as approximate. Alternative-clustering results are presented in Table 3 and the Results. These checks were not extended to regional or macro-regional estimates.

Prevalence estimates used household-cluster Taylor linearization (Lumley, 2004), with logit-transformed confidence intervals. Post hoc place-specific and regional estimates used household-cluster influence-function linearization that incorporated uncertainty in the standardization population. Regional calculations used the stored coefficients from the core models. Macro-regional standard errors were checked against a 200-replicate household-cluster bootstrap. Intervals were reported only when models converged with full rank and no separation, each macro-region-by-education cell contained at least 10 events and 10 non-events, and bootstrap and linearized standard errors showed acceptable agreement.

### *2.9. Sensitivity Analyses and Diagnostics*

Prespecified sensitivity analyses examined alternative outcome definitions, including exclusion of holidays and separate cultural/leisure components; additional covariate adjustment; alternative income specifications; restriction to self-respondents; alternative variance estimators; and alternative age specifications. Income was modeled using weighted quintiles with an indicator for 7500 TL or a square-root transformation. The self-response analysis included 10,348 respondents. Variance specifications included reconstructed-group clustering, an unclustered bootstrap and regional pseudo-strata. Age was alternatively represented using five-year categories, a linear term or a five-knot spline.

Additional checks assessed support for education-by-sex interactions, alternative coding of “not applicable” courtyard responses, Firth-penalized estimation for sparse civic participation events (Firth, 1993) and omission of each NUTS-1 region in turn. As a prespecified weighting diagnostic, the four confirmatory contrasts were also re-estimated without survey weights (point estimates only). Model diagnostics examined rank, convergence, collinearity, calibration and residuals, without identifying material concerns. Penalized smooths fitted using restricted maximum likelihood (Wood, 2017) remained within the spline confidence bands, so the prespecified five-knot fallback was not required.

### *2.10. Supplementary, Exploratory and Post Hoc Analyses*

Organized civic participation was prespecified as a supplementary outcome, and worship-site courtyard use was added as an exploratory outcome before modeling. Analyses of individual places, composite indicators and regional patterns were developed after the principal results were known.

Regional summaries covered six participation domains, standardized probabilities for the two confirmatory outcomes, education gaps within macro-regions and use of individual places. Pearson correlations across the 12 NUTS-1 regions were calculated as unweighted ecological descriptions. Regional differences and overlapping confidence intervals were interpreted descriptively; no formal test of regional heterogeneity was performed. Contextual analyses described companions, reasons for using or avoiding open areas and the ability to leave home without assistance. Exploratory and post hoc estimates were not adjusted for multiple testing and were interpreted as hypothesis-generating.

### *2.11. Disclosure Control*

To protect respondent confidentiality, percentages were reported only for cells containing at least 10 events and 10 non-events. Complementary suppression was applied where necessary to prevent indirect disclosure. Suppressed estimates were labeled “n.p.”; event counts and survey-weighted population totals were not reported.

### *2.12. Software and Analytical Prespecification*

Analyses were conducted primarily in R 4.6.1 (R Core Team, 2026), using the survey (Lumley, 2004), splines, mgcv (Wood, 2017) and brglm2 packages. Independent computational validation was performed in Python, which was also used for post hoc analyses and publication outputs.

An internal protocol established the confirmatory hypotheses, outcomes, estimands, decision rules and sensitivity analyses before education–participation associations were examined. Amendments made before modeling introduced exploratory courtyard analyses and additional sensitivity checks without changing the confirmatory hypotheses or multiplicity-adjustment family. The protocol was not publicly registered but is available on request. Other place-specific and regional analyses were developed post hoc.

### *2.13. Use of Generative Artificial Intelligence*

Generative artificial intelligence (AI) was used to support literature screening, research documentation, language editing and checks of analysis code. The authors specified the analytical procedures, reviewed and validated the code, results and manuscript text, and accept full responsibility for the published work.

### *2.14. Ethical Considerations*

This study was a secondary analysis of microdata from the Türkiye Older Persons Profile Survey 2023, collected by the Turkish Statistical Institute (TÜİK). The microdata were released without names or addresses under TÜİK’s regulations on data privacy and confidential data security pursuant to the Statistics Law of Türkiye No. 5429 (Turkish Statistical Institute, 2024b). The authors had no contact with survey participants, and no additional ethics approval was required for this secondary analysis. The survey fieldwork was conducted by TÜİK; the authors analyzed the released microdata and did not recruit or contact participants.

## 3. Results

### *3.1. Study Population and Participation*

The analytic population comprised 11,657 adults aged 65 years or older, of whom 55.6% were women; the survey-weighted mean age was 73.3 years (Table 2). Educational attainment was low, with substantial differences between women and men. Among women, 36.9% had not attended school and could not read or write, compared with 6.6% of men. Conversely, 32.5% of men had completed at least lower-secondary education, compared with 13.4% of women. Some dependence in ADL was reported by 22.8% of respondents, and 27.1% reported severe difficulty walking or climbing steps. Proxy interviews accounted for 11.6% of the analytic population.

**Table 2.** Characteristics of adults aged 65 years and over, overall and by sex (TYPA 2023).

| Characteristic | All | Men | Women |
| --- | --- | --- | --- |
| Respondents, unweighted $n$ | 11,657 | 5,232 | 6,425 |
| Age, years: weighted mean (SD) | 73.3 (6.8) | 72.7 (6.4) | 73.9 (7.1) |
| Equivalized household income, TL/month: weighted median (IQR) | 7,500 (5,250–11,500) | 7,572 (5,141–12,000) | 7,500 (5,288–11,250) |
| *Sex* | | | |
| Male | 5,232 (44.4) | 5,232 (100.0) | – |
| Female | 6,425 (55.6) | – | 6,425 (100.0) |
| *Age group, years* | | | |
| 65–69 | 4,412 (37.3) | 2,093 (40.2) | 2,319 (35.0) |
| 70–74 | 3,108 (26.9) | 1,480 (27.6) | 1,628 (26.3) |
| 75–79 | 1,997 (17.0) | 860 (16.6) | 1,137 (17.3) |
| 80–84 | 1,237 (10.9) | 493 (9.6) | 744 (11.9) |
| 85+ | 903 (7.9) | 306 (6.0) | 597 (9.4) |
| *Education* | | | |
| L1 No schooling, illiterate | 2,808 (23.4) | 357 (6.6) | 2,451 (36.9) |
| L2 No schooling, literate | 1,091 (9.0) | 374 (6.7) | 717 (10.9) |
| L3 Primary | 5,262 (45.7) | 2,815 (54.3) | 2,447 (38.8) |

| **Characteristic** | **All** | **Men** | **Women** |
| --- | --- | --- | --- |
| L4 Lower secondary or higher | 2,496 (21.8) | 1,686 (32.5) | 810 (13.4) |
| *NUTS-1 region: West macro-region* | | | |
| TR1 İstanbul | 1,203 (14.5) | 509 (13.8) | 694 (15.0) |
| TR2 West Marmara | 893 (6.4) | 423 (6.7) | 470 (6.1) |
| TR3 Aegean | 1,552 (17.3) | 716 (17.8) | 836 (16.8) |
| TR4 East Marmara | 1,165 (11.0) | 530 (11.2) | 635 (10.9) |
| *NUTS-1 region: Central–South macro-region* | | | |
| TR5 West Anatolia | 1,050 (8.6) | 469 (8.5) | 581 (8.7) |
| TR6 Mediterranean | 1,247 (13.6) | 557 (13.6) | 690 (13.6) |
| TR7 Central Anatolia | 757 (5.0) | 330 (4.7) | 427 (5.1) |
| *NUTS-1 region: Black Sea macro-region* | | | |
| TR8 West Black Sea | 1,086 (8.2) | 480 (8.1) | 606 (8.2) |
| TR9 East Black Sea | 765 (5.1) | 337 (5.0) | 428 (5.1) |
| *NUTS-1 region: East macro-region* | | | |
| TRA Northeast Anatolia | 503 (2.0) | 227 (2.0) | 276 (2.0) |
| TRB Central East Anatolia | 689 (3.3) | 321 (3.4) | 368 (3.2) |
| TRC Southeast Anatolia | 747 (5.1) | 333 (5.0) | 414 (5.2) |
| *Equivalized household income, weighted quintile group* | | | |
| Q1 | 1,645 (14.3) | 651 (12.9) | 994 (15.3) |
| Q2 | 3,099 (25.6) | 1,358 (24.6) | 1,741 (26.3) |
| Q3 | 2,408 (20.1) | 1,085 (19.9) | 1,323 (20.3) |
| Q4 | 2,249 (19.8) | 1,053 (20.6) | 1,196 (19.2) |
| Q5 | 2,256 (20.2) | 1,085 (21.9) | 1,171 (18.8) |
| *ADL dependence (Katz index)* | | | |
| Any | 2,649 (22.8) | 932 (17.3) | 1,717 (27.2) |
| None | 9,008 (77.2) | 4,300 (82.7) | 4,708 (72.8) |
| *Seeing difficulty* | | | |
| None or some | 10,478 (89.9) | 4,781 (91.6) | 5,697 (88.6) |
| Severe (a lot of difficulty or cannot do) | 1,179 (10.1) | 451 (8.4) | 728 (11.4) |
| *Hearing difficulty* | | | |
| None or some | 10,419 (89.4) | 4,699 (90.0) | 5,720 (89.0) |
| Severe (a lot of difficulty or cannot do) | 1,238 (10.6) | 533 (10.0) | 705 (11.0) |
| *Walking or climbing steps difficulty* | | | |
| None or some | 8,505 (72.9) | 4,280 (81.8) | 4,225 (65.7) |
| Severe (a lot of difficulty or cannot do) | 3,152 (27.1) | 952 (18.2) | 2,200 (34.3) |
| *Remembering or concentrating difficulty* | | | |
| None or some | 10,022 (86.2) | 4,757 (91.3) | 5,265 (82.0) |
| Severe (a lot of difficulty or cannot do) | 1,635 (13.8) | 475 (8.7) | 1,160 (18.0) |
| *Respondent type* | | | |
| Self | 10,348 (88.4) | 4,703 (89.4) | 5,645 (87.6) |
| Proxy | 1,309 (11.6) | 529 (10.6) | 780 (12.4) |

Values are unweighted $n$ (survey-weighted column %) unless stated otherwise; weighted population totals are not reported. Income: monthly household income equivalized with the modified OECD scale; quintile groups are weighted, with tied values kept together, so group shares are not exactly 20%. Education: highest completed level; for respondents without completed schooling, self-reported literacy. Macro-regions are investigator-defined groupings, not an official TÜİK classification. All cells contain at least 10 respondents. ADL, activities of daily living; IQR, interquartile range; SD, standard deviation; TL, Turkish lira.

Weekly neighbor contact was reported by 74.0% of respondents (95% CI 72.9–75.0), whereas 42.5% (41.4–43.6) reported cultural/leisure participation (Table 3). Eating out was the most common cultural/leisure component (37.0%), followed by holidays (17.2%), visits to museums or archaeological sites (6.0%) and cinema or theater attendance (3.1%). Organized civic participation was uncommon (4.2%; 3.8–4.7). Among respondents for whom the relevant place-use items were applicable, 32.7% (31.7–33.7) reported using a worship-site courtyard or garden, and 70.8% used at least one of the seven settings included in the original outdoor-use composite (Table 4).

### 3.2. Education Inequalities Across Participation Domains

The two confirmatory participation outcomes exhibited markedly different educational gradients (Table 3; Figure 1A). The standardized probability of cultural/leisure participation increased progressively from 24.5% at L1 (no schooling and unable to read or write) to 32.5% at L2, 41.8% at L3 and 66.1% at L4 (lower-secondary education or higher). The adjusted $L4 - L1$ difference was +41.6 pp (95% CI 38.3–44.9; Holm-adjusted $p < 0.001$), supporting H1.

Weekly neighbor contact followed a contrasting pattern. Standardized probabilities were similar across L1, L2 and L3 (74.2%, 75.0% and 76.8%, respectively), but were lower at L4 (67.5%). The corresponding $L4 - L1$ gap was $-6.6$ pp ($-10.0$ to $-3.2$). Consequently, the difference between the cultural/leisure and neighbor-contact education gaps was +48.2 pp (43.6–52.8; Holm-adjusted $p < 0.001$), supporting H2. The results therefore identified not merely a difference in the strength of educational gradients, but gradients in opposing directions for the two outcomes.

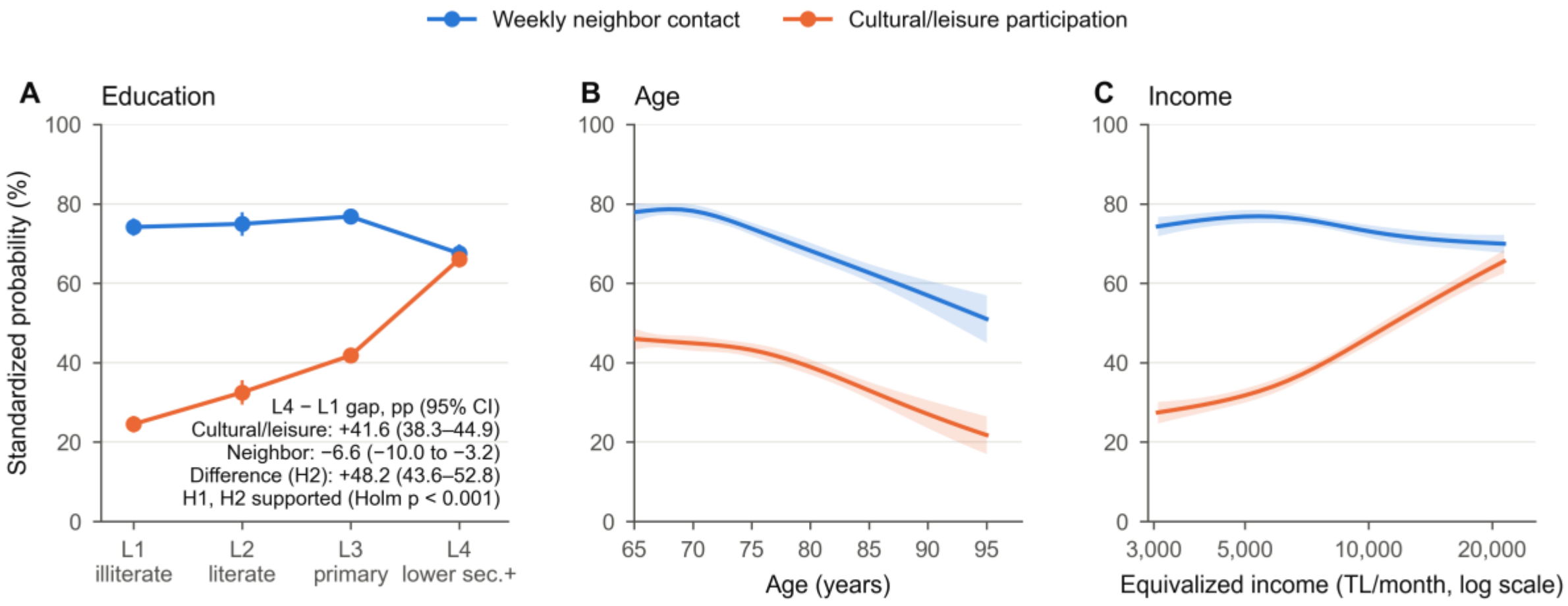

**Figure 1.** Weekly neighbor contact and cultural/leisure participation among adults aged 65 years and over in Türkiye (TYPA 2023; $n = 11,657$): standardized probabilities by (**A**) education, (**B**) age and (**C**) equivalized household income. Panels A and B use the core model (education, sex, age spline and NUTS-1 region); Panel C additionally includes an income spline, displayed across the survey-weighted 5th to 95th income percentiles on a logarithmic scale. Error bars and bands indicate approximate design-based 95% confidence intervals based on the household-cluster bootstrap. Education: L1, no schooling and unable to read or write; L2, no schooling but literate; L3, primary education; L4, lower-secondary education or higher.

The difference between domains was also evident on the prespecified relative scale. The ratio of standardized probabilities at L4 and L1 was 2.70 for cultural/leisure participation and 0.91 for neighbor contact; the difference between their log risk ratios was 1.085 (95% CI 0.979–1.192). Both confirmatory findings met the prespecified robustness criteria, with little change under alternative clustering or other sensitivity specifications (Table 3, Panel B). Sequential omission of individual NUTS-1 regions yielded cultural/leisure education gaps of +39.9 to +43.8 pp and cross-domain contrasts of +45.3 to +50.8 pp. Crude education gaps were +46.9 pp for cultural/leisure participation and $-6.0$ pp for neighbor contact, indicating that the contrasting patterns were also present before covariate adjustment.

Positive educational gradients were observed across the cultural/leisure components. The adjusted $L4 - L1$ gaps were +38.4 pp (35.1–41.7) for eating out and +28.2 pp (25.5–31.0) for holidays. Cultural-venue participation, examined descriptively under the sparse-component rule, increased from 0.8% at L1 to 22.1% at L4.

**Table 3.** Education inequalities in weekly neighbor contact and cultural/leisure participation among adults aged 65 years and over: prevalence, standardized probabilities and confirmatory tests.

**Panel A. Prevalence and standardized probabilities by education**

| Outcome and estimate | Overall | L1 | L2 | L3 | L4 | L4 − L1, pp (95% CI) |
| --- | --- | --- | --- | --- | --- | --- |
| *Crude weighted prevalence, % (95% CI)* | | | | | | |
| Weekly neighbor contact | 74.0 (72.9–75.0) | 73.3 (71.4–75.2) | 74.1 (70.9–77.0) | 77.4 (76.0–78.8) | 67.3 (65.1–69.5) | −6.0 (−8.9 to −3.1) |
| Cultural/leisure participation (any of four) | 42.5 (41.4–43.6) | 21.7 (20.0–23.4) | 31.6 (28.6–34.7) | 42.8 (41.2–44.5) | 68.6 (66.4–70.7) | +46.9 (44.2–49.6) |
| Restaurant/lokanta (6 m) | 37.0 (35.9–38.1) | 18.2 (16.7–19.9) | 27.1 (24.3–30.0) | 37.2 (35.7–38.8) | 60.7 (58.4–63.0) | — |
| Holiday (12 m) | 17.2 (16.3–18.1) | 6.2 (5.3–7.4) | 10.1 (8.3–12.3) | 14.5 (13.4–15.7) | 37.5 (35.2–39.8) | — |
| *Standardized probability, % (95% CI)* | | | | | | |
| Weekly neighbor contact | — | 74.2 (71.9–76.4) | 75.0 (72.0–78.0) | 76.8 (75.3–78.2) | 67.5 (65.3–69.8) | −6.6 (−10.0 to −3.2) |
| Cultural/leisure participation (H1) | — | 24.5 (22.4–26.6) | 32.5 (29.4–35.6) | 41.8 (40.2–43.4) | 66.1 (63.9–68.3) | +41.6 (38.3–44.9) |
| Restaurant/lokanta | — | 20.3 (18.4–22.2) | 27.8 (24.8–30.7) | 36.3 (34.7–37.9) | 58.7 (56.4–61.0) | +38.4 (35.1–41.7) |
| Holiday | — | 7.0 (5.8–8.2) | 10.3 (8.3–12.4) | 14.3 (13.1–15.5) | 35.2 (32.9–37.5) | +28.2 (25.5–31.0) |
| *Sex-specific standardized probability, % (95% CI)* | | | | | | |
| Weekly neighbor contact, men | — | 68.3 (62.7–74.0) | 71.5 (66.4–76.6) | 75.5 (73.7–77.3) | 66.9 (64.4–69.4) | −1.4 (−7.7 to 4.8) |
| Weekly neighbor contact, women | — | 75.9 (74.0–77.9) | 77.1 (73.7–80.4) | 77.8 (75.9–79.6) | 66.9 (63.7–70.1) | −9.0 (−12.9 to −5.1) |
| Cultural/leisure participation, men | — | 28.2 (22.6–33.9) | 31.6 (26.1–37.0) | 43.7 (41.8–45.6) | 65.6 (63.2–67.9) | +37.3 (31.1–43.6) |
| Cultural/leisure participation, women | — | 23.5 (21.5–25.4) | 32.6 (29.0–36.2) | 40.0 (37.9–42.1) | 68.2 (64.8–71.6) | +44.8 (40.7–48.8) |

**Panel B. Confirmatory tests (Holm adjustment across the four tests)**

| Hypothesis | Outcome: estimand | Estimate, pp (95% CI) | $p$ | $p$ (Holm) | 95% CI, alternative clustering | $p$ (Holm), alternative clustering | Range across sensitivity analyses | Decision (grade) |
| --- | --- | --- | --- | --- | --- | --- | --- | --- |
| H1 | Cultural/leisure: L4 − L1 gap | +41.6 (38.3–44.9) | <0.001 | <0.001 | 37.9–45.2 | <0.001 | +40.7 to +41.8 (k = 8) | Supported (robust) |
| H2 | Δ: cultural/leisure gap − neighbor-contact gap | +48.2 (43.6–52.8) | <0.001 | <0.001 | 42.8–53.6 | <0.001 | +47.3 to +49.5 (k = 8) | Supported (robust) |
| H3 | Neighbor contact: DiD (women − men) | −7.6 (−14.2 to −0.9) | 0.0257 | 0.0513 | −14.4 to −0.7 | 0.0615 | −7.6 to −7.2 (k = 7); $p$ (Holm) 0.0498–0.0706 | Not supported |
| H3 | Cultural/leisure: DiD (women − men) | +7.4 (0.6–14.3) | 0.0332 | 0.0513 | 0.4–14.5 | 0.0615 | +7.2 to +9.4 (k = 8); $p$ (Holm) 0.0329–0.0706 | Not supported |

**Panel C. Education gaps with further adjustment (descriptive)**

| Adjustment | Cultural/leisure gap, pp (95% CI) | Neighbor-contact gap, pp (95% CI) | Δ, pp (95% CI) |
| --- | --- | --- | --- |
| Core model: education, sex, age (spline), NUTS-1 region | +41.6 (38.3–44.9) | −6.6 (−10.0 to −3.2) | +48.2 (43.6–52.8) |
| + equivalized household income (spline) | +26.5 (22.8–30.3) | −4.0 (−7.6 to −0.5) | +30.6 (25.6–35.6) |
| + income, any ADL dependence, four severe functional difficulties, proxy interview | +22.6 (18.8–26.4) | −8.1 (−11.6 to −4.5) | +30.6 (25.6–35.7) |

Crude prevalences are survey-weighted. Standardized probabilities are marginal predictions over all 11,657 respondents with education (and, in the sex-specific rows, sex) set to each level, Equations (1) and (2), from the core model or the core model with education × sex terms.

Panel B: two-sided $z$ tests with household-cluster bootstrap standard errors ($B = 1000$); familywise $\alpha = 0.05$. Alternative clustering: 2263 unconfirmed groups reconstructed from household identifiers, not verified survey primary sampling units (Section 2.8). Range across sensitivity analyses: point estimates across $k$ analyses (without holidays, self-respondents only, three alternative age specifications, unclustered bootstrap, alternative clustering, regions as pseudo-strata) and, for H3, the Holm-adjusted $p$ values within them. The two Holm-adjusted $p$ values for H3 are identical by construction of the step-down procedure. Panel C: changes between rows are not mediation estimates.

Approximate design-based 95% CIs (household clustering). Education: L1, no schooling, illiterate; L2, no schooling, literate; L3, primary; L4, lower secondary or higher. 6 m and 12 m, past 6 and 12 months; ADL, activities of daily living; DiD, difference-in-differences; pp, percentage points; —, not applicable.

Additional adjustment attenuated, but did not eliminate, the cultural/leisure education gap (Table 3, Panel C). Adding equivalized household income reduced the gap from +41.6 to +26.5 pp (22.8–30.3). Further inclusion of functional capacity and proxy interview status reduced it to +22.6 pp (18.8–26.4). The cross-domain contrast remained +30.6 pp under both further-adjusted specifications. Alternative income models yielded cross-domain contrasts of +32.0 and +32.5 pp.

These changes describe associations under different adjustment sets and do not identify causal or mediating contributions.

### *3.3. Sex-Specific Patterns*

The estimated education gaps differed numerically between women and men, but neither confirmatory test of sex modification met the prespecified Holm-adjusted significance threshold (Table 3, Panel B). For neighbor contact, the L4 − L1 gap was −9.0 pp (−12.9 to −5.1) among women and −1.4 pp (−7.7 to 4.8) among men. For cultural/leisure participation, the corresponding gaps were +44.8 pp (40.7–48.8) and +37.3 pp (31.1–43.6), respectively (Figure 2A,B).

The women-minus-men difference-in-differences was −7.6 pp (−14.2 to −0.9; unadjusted $p = 0.0257$) for neighbor contact and +7.4 pp (0.6–14.3; unadjusted $p = 0.0332$) for cultural/leisure participation. Both Holm-adjusted $p$ values were 0.0513, marginally above the familywise 0.05 threshold. H3 was therefore not supported under the primary confirmatory decision rule.

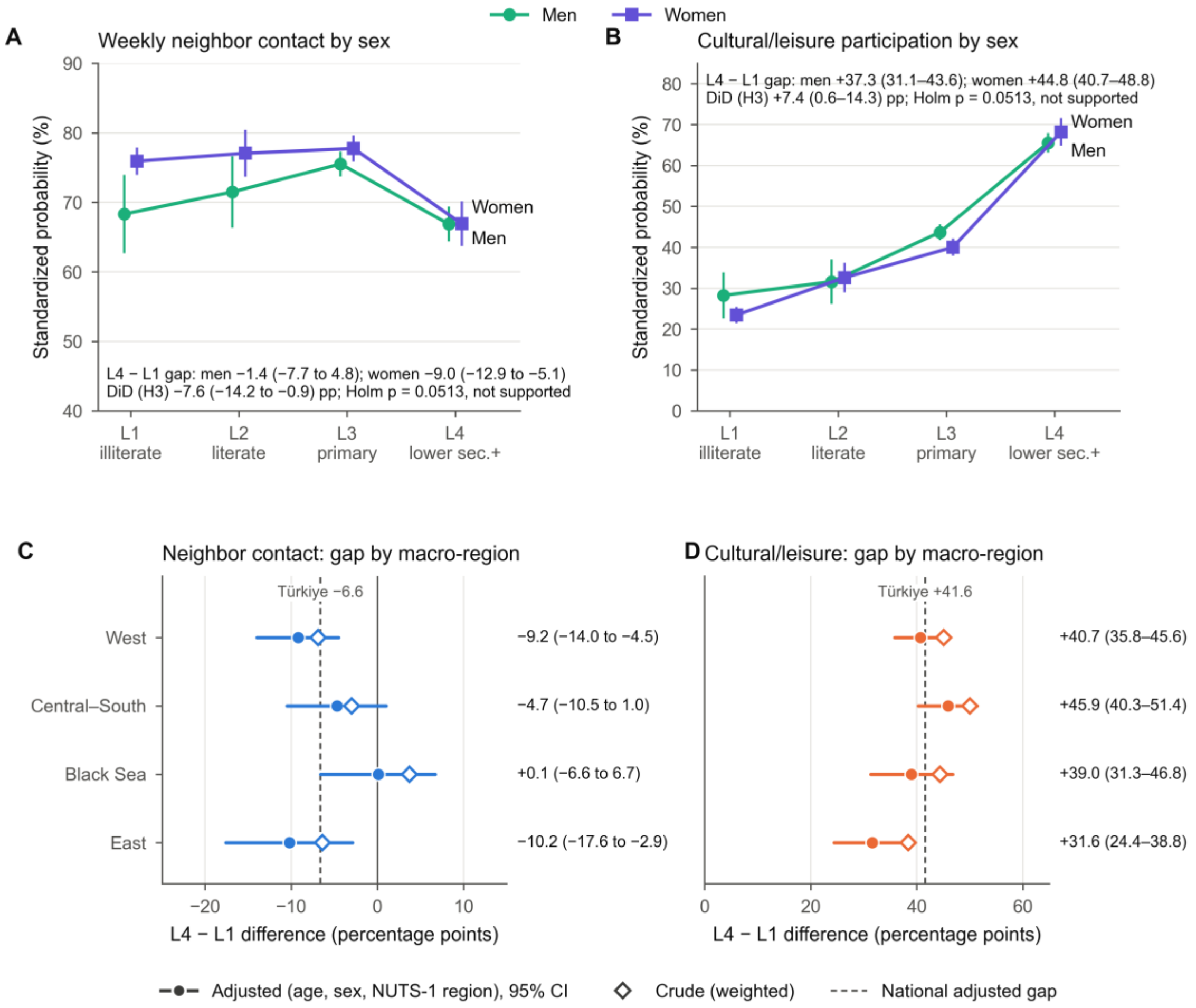

**Figure 2.** Education inequalities by sex and macro-region. (**A**,**B**) Standardized probabilities by education for women and men, estimated from the core model with education-by-sex interactions and standardized to the age and regional distribution of the full analytic population. Error bars indicate approximate 95% confidence intervals under household clustering. DiD denotes the women-minus-men difference in the L4 − L1 education gap. (**C**,**D**) Post hoc exploratory L4 − L1 gaps by investigator-defined macro-region: filled circles indicate adjusted estimates (Equation (4)) with approximate 95% confidence intervals; open diamonds indicate crude survey-weighted differences. Dashed lines indicate national adjusted gaps from the core model. No formal test of regional heterogeneity was performed.

The proximity of the adjusted $p$ values to 0.05 warrants careful interpretation. Although both unadjusted confidence intervals excluded zero, the estimated Monte Carlo uncertainty could move the Holm-adjusted $p$ value for neighbor contact across approximately 0.043–0.060. Deterministic linearization produced a value of 0.0521, while alternative variance specifications yielded values between 0.059 and 0.071. Across interpretive sensitivity analyses, Holm-adjusted $p$ values ranged from 0.0329 to 0.0706. Supplementary three-degree-of-freedom tests yielded $p = 0.098$ for neighbor contact and $p = 0.030$ for cultural/leisure participation on the additive scale, and $p = 0.073$ and $p = 0.033$, respectively, on the multiplicative scale. These analyses indicate uncertainty about sex modification rather than establishing either a difference or equivalence between women and men at the prespecified familywise threshold.

### *3.4. Age and Income Profiles*

Both confirmatory outcomes showed declining standardized participation probabilities at older ages, although their profiles differed (Figure 1B). Weekly neighbor contact remained relatively stable between ages 65 and 70 (77.9% and 78.2%), before decreasing to 62.6% at age 85 and 51.0% at age 95. Cultural/leisure participation declined more gradually from 46.0% at age 65 to 43.2% at 75, followed by a more pronounced reduction to 33.0% at 85 and 21.8% at 95. Penalized smoothing estimates remained within the 95% confidence bands of the prespecified spline model. These profiles were descriptive; formal linearity testing was not undertaken. The confirmatory education contrasts remained stable across alternative age specifications (Table 3, Panel B).

Income gradients also differed by participation domain (Figure 1C). Across the weighted 5th to 95th percentiles of monthly equivalized household income (3067–21,360 TL), the standardized probability of cultural/leisure participation increased from 27.4% to 65.5%. The increase was relatively gradual at lower incomes and steeper through the middle and upper portions of the logarithmic income scale. Neighbor contact varied within a narrower range, increasing from 74.3% at the lowest income to 76.9% near 5400 TL before declining to 69.9% at the highest income.

### *3.5. Civic Participation and Cultural Venues*

Organized civic participation was uncommon, with both civil-society organization membership and volunteering concentrated among respondents at the highest education level (Table 4). Values for L1 and L2 were withheld under disclosure-control rules. The prespecified supplementary model estimated an adjusted L4 − L1 gap of +9.3 pp (7.8–10.9). Firth-penalized estimation changed this estimate by only 0.01 pp. Civic participation was more frequent among men, with a larger sex difference in organizational membership than in volunteering.

**Table 4.** Organized civic participation, worship-site courtyard/garden use, cultural venues and outdoor and community place use among adults aged 65 years and over: weighted prevalence by sex and education, and adjusted education gaps.

| Domain | $n$ | Overall, % (95% CI) | Men, % | Women, % | L1, % | L2, % | L3, % | L4, % | Adjusted L4 – L1, pp (95% CI) |
|---|---|---|---|---|---|---|---|---|---|
| *Organized civic participation (supplementary, prespecified)* | | | | | | | | | |
| CSO membership or volunteering (past or current) | 11,657 | 4.2 (3.8–4.7) | 6.5 | 2.4 | n.p. | n.p. | 3.1 | 11.8 | +9.3 (7.8–10.9)[a] |
| CSO membership | 11,657 | 2.1 (1.9–2.4) | 3.9 | 0.7 | n.p. | n.p. | n.p. | 6.9 | — |
| Volunteering (past or current) | 11,657 | 3.0 (2.6–3.4) | 4.0 | 2.1 | n.p. | n.p. | 2.2 | 7.9 | — |
| *Worship-site courtyard/garden use (exploratory, prespecified)* | | | | | | | | | |
| Worship-site courtyard/garden use | 10,992 | 32.7 (31.7–33.7) | 53.4 | 15.6 | 16.4 | 27.8 | 40.1 | 36.0 | −1.3 (−4.5 to 1.8)[b] |
| *Cultural-venue participation (descriptive only)* | | | | | | | | | |
| Cinema/theater or museum (12 m) | 11,657 | 7.0 (6.5–7.7) | 8.1 | 6.2 | 0.8 | 2.2 | 4.0 | 22.1 | — |
| Cinema/theater (12 m) | 11,657 | 3.1 (2.8–3.5) | 3.3 | 3.0 | n.p. | n.p. | n.p. | n.p. | — |
| Museum/archaeological site (12 m) | 11,657 | 6.0 (5.5–6.6) | 6.9 | 5.3 | n.p. | n.p. | n.p. | n.p. | — |
| *Outdoor and community places (post hoc exploratory)* | | | | | | | | | |

| Domain | *n* | Overall, % (95% CI) | Men, % | Women, % | L1, % | L2, % | L3, % | L4, % | Adjusted L4 − L1, pp (95% CI) |
|---|---|---|---|---|---|---|---|---|---|
| All outdoor places (original composite) | n.p. | 70.8 (69.8–71.8) | 81.1 | 62.4 | 54.6 | 63.7 | 73.6 | 84.3 | +13.8 (10.7–16.9)[c] |
| Outdoor places without worship-site courtyard (original composite) | 11,258 | 67.2 (66.1–68.3) | 74.8 | 61.0 | 52.1 | 59.4 | 69.3 | 81.4 | +15.6 (12.4–18.9)[c] |
| All outdoor places without private garden | n.p. | 62.8 (61.7–63.9) | 77.6 | 50.7 | 39.8 | 54.5 | 66.8 | 81.3 | +20.8 (17.5–24.1)[c] |
| Public open/community space | 11,275 | 67.2 (66.1–68.2) | 80.0 | 56.7 | 44.4 | 59.0 | 71.5 | 84.7 | +20.5 (17.4–23.7)[c] |
| Parks | 10,896 | 42.2 (41.0–43.3) | 49.0 | 36.6 | 22.4 | 34.4 | 42.2 | 64.6 | +30.6 (27.0–34.1)[c] |
| Picnic areas | 10,813 | 28.7 (27.7–29.8) | 32.7 | 25.5 | 15.4 | 21.4 | 29.7 | 43.0 | +19.9 (16.6–23.3)[c] |
| Nation gardens (public) | 9,829 | 10.6 (9.9–11.4) | 13.2 | 8.6 | 3.1 | 7.8 | 11.2 | 18.6 | +12.2 (10.0–14.3)[c] |
| Seaside/coast | n.p. | 22.1 (21.1–23.2) | 26.5 | 18.6 | 6.4 | 11.5 | 18.9 | 47.8 | +33.2 (30.3–36.2)[c] |
| Market place/fair/exhibition areas | 10,789 | 38.5 (37.4–39.6) | 45.5 | 32.8 | 18.1 | 27.2 | 42.2 | 55.8 | +23.9 (20.5–27.3)[c] |
| Village square | 9,595 | 21.3 (20.3–22.3) | 30.1 | 14.2 | 15.3 | 19.2 | 26.8 | 16.7 | −8.7 (−11.7 to −5.6)[c] |
| Private garden or courtyard (own building or residence) | 10,933 | 44.8 (43.6–45.9) | 48.4 | 41.8 | 36.9 | 40.6 | 46.6 | 50.8 | +7.6 (3.8–11.3)[c] |

Weighted prevalence (%); approximate design-based 95% CIs (household clustering) are shown for the overall prevalence and the adjusted gap only. *n*, unweighted base of the overall estimate; sex- and education-specific bases are not shown, to prevent recovery of small counts by differencing. Adjusted gaps are standardized L4 − L1 differences, estimated without tests:

[a] parsimonious model (education, sex, linear age);

[b] core model fitted on respondents to whom the item applied;

[c] post hoc models with the core-model covariates. Gaps marked [b] are standardized over respondents to whom the item applied, and gaps marked [c] over all respondents. Composite definitions as in Table 1; education levels as in Table 3.

n.p., not published (disclosure control): fewer than 10 events or non-events, complementary suppression, or, for bases, a value that another published base would expose by subtraction. CSO, civil-society organization; pp, percentage points; 12 m, past 12 months; —, not estimated.

Cultural-venue participation was reported by 7.0% of respondents (95% CI 6.5–7.7) during the preceding 12 months. Museum or archaeological-site visits accounted for 6.0%, and cinema or theater attendance for 3.1%. Participation was concentrated at the highest education level, with comparatively little variation by sex (Table 4). Estimates remained descriptive under the prespecified sparse-component rule. When markets and fairs were incorporated, prevalence of the broader urban/cultural indicator increased to 38.0% (36.9–39.1), demonstrating the substantial effect of including everyday commercial settings in the definition.

### *3.6. Outdoor and Community Places*

Worship-site courtyard use was examined as a prespecified exploratory outcome. Analyses of other individual places, outdoor-use composites and regional patterns were developed after the principal results were known and are therefore presented as post hoc exploratory findings.

Worship-site courtyard or garden use illustrated the importance of distinguishing crude from adjusted educational patterns (Table 4; Figure 3). Crude prevalence increased from 16.4% at L1 to 40.1% at L3, before declining to 36.0% at L4. After adjustment for sex, age and region, however, the L4 − L1 gap was −1.3 pp (−4.5 to 1.8). Treating “not applicable” responses as non-use yielded a similar estimate of −0.6 pp. The L1 group consisted predominantly of women (2451 of 2808 respondents; Table 2), among whom courtyard use was comparatively uncommon. Differences in sex composition may therefore have contributed to the crude educational gradient, although this explanation was not formally tested.

In the pooled education-by-sex interaction model, the adjusted L4 − L1 courtyard-use gap was −8.8 pp (−15.7 to −1.9) among men and +2.4 pp (−0.6 to 5.4) among women. This model shared age and regional effects across sexes. In the separately fitted male model, the corresponding gap was −6.3 pp (−13.3 to 0.7). The women-minus-men difference in gaps was +11.2 pp (4.1–18.4), reported descriptively because inferential testing lay outside the prespecified plan. Standardized courtyard use declined from 37.4% at age 65 to 10.2% at age 95; 55.7% of users reported visiting mostly alone.

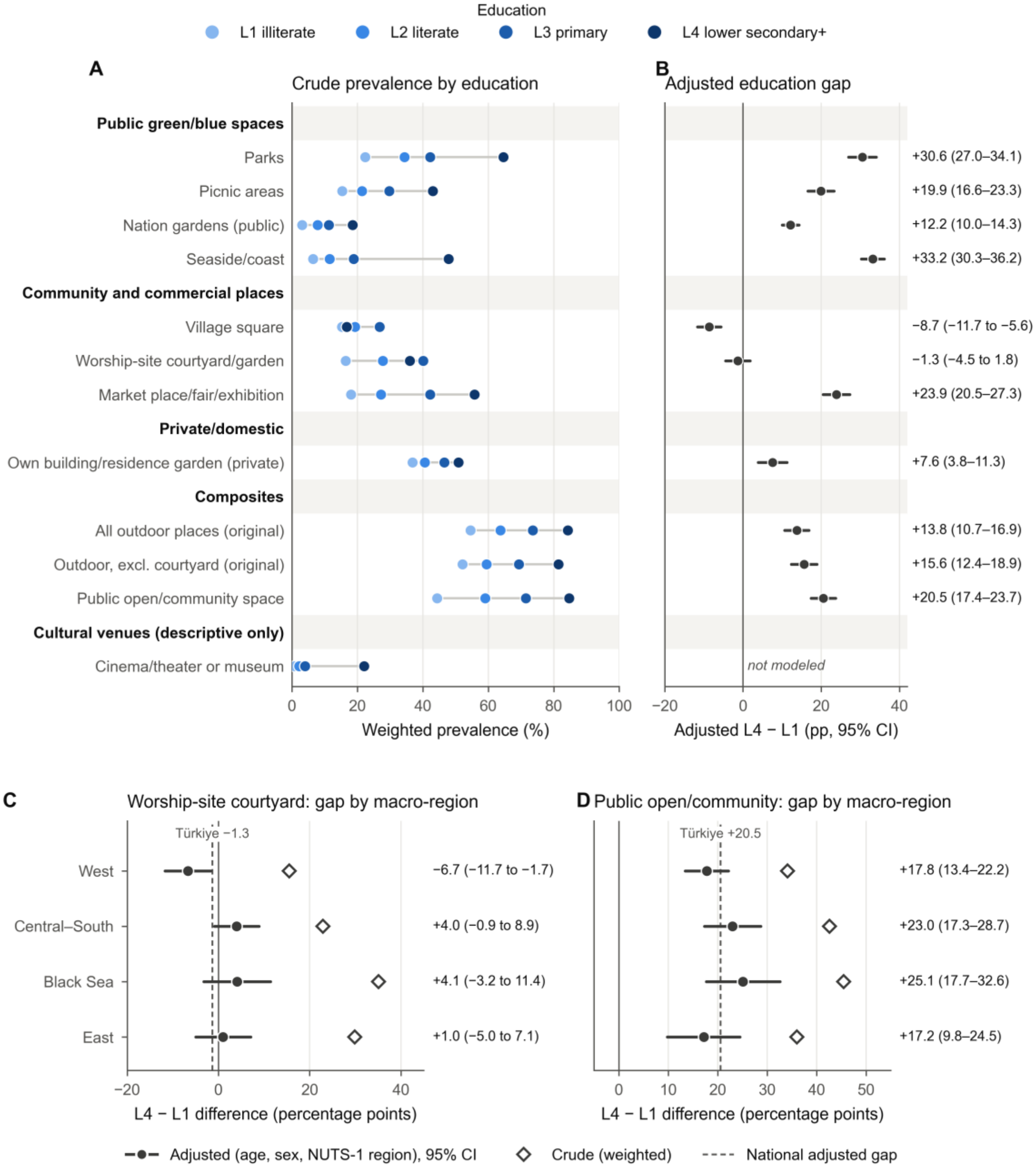

**Figure 3.** Use of outdoor, community and cultural places by education among adults aged 65 years and over. Except for the prespecified exploratory worship-site courtyard analysis, place-specific comparisons were post hoc and exploratory. Row groupings are descriptive display categories rather than tested classifications; “Own building/residence garden (private)” denotes the private garden. (**A**) Crude survey-weighted prevalence by education, excluding “not applicable” responses; gray lines connect the lowest and highest values. (**B**) Adjusted L4 − L1 differences in percentage points, with approximate 95% confidence intervals, estimated using core-model covariates. The worship-site courtyard estimate comes from the prespecified exploratory model; cultural venues were reported descriptively without modeling. Composite definitions appear in Table 1. (**C,D**) Post hoc exploratory adjusted (filled circles) and crude (open diamonds) L4 − L1 gaps in worship-site courtyard and public open/community-space use by investigator-defined macro-region. Dashed lines indicate national adjusted gaps from the core model. No formal test of regional heterogeneity was performed.

Post hoc place-specific analyses revealed educational gradients that differed substantially in both magnitude and direction (Table 4; Figure 3A,B). The largest positive adjusted L4 − L1 gaps were observed for seaside or coastal settings (+33.2 pp; 30.3–36.2) and parks (+30.6 pp; 27.0–34.1). Positive gaps were also found for picnic areas (+19.9 pp; 16.6–23.3), nation gardens (+12.2 pp; 10.0–14.3) and markets, fairs or exhibition areas (+23.9 pp; 20.5–27.3). In contrast, village-square use exhibited an inverse adjusted gradient of −8.7 pp (−11.7 to −5.6), although crude prevalence peaked at L3 and was similar at L1 and L4. Private-garden use showed a smaller positive gap of +7.6 pp (3.8–11.3).

Combining these settings into broader indicators substantially reduced the visibility of their contrasting gradients. The original all-outdoor composite, incorporating worship-site courtyards and private gardens, had an adjusted L4 − L1 gap of +13.8 pp (10.7–16.9). Alternative treatments of “not applicable” responses yielded +15.4 and +14.1 pp. Excluding worship-site courtyards produced a gap of +15.6 pp (12.4–18.9), whereas excluding private gardens increased the gap to +20.8 pp (17.5–24.1). The public open/community-space composite yielded +20.5 pp (17.4–23.7). Thus, composite education gaps of approximately 14–21 pp incorporated individual-place differences ranging from −8.7 to +33.2 pp (Table 4; Figure 3B).

Place use also differed by sex, although the magnitude of these differences varied considerably across settings. Crude use of every public place was higher among men, particularly for worship-site courtyards and village squares (Table 4). After adjustment and standardization, sex differences were close to zero for seaside settings (women minus men: +0.3 pp; 95% CI −1.1 to 1.6), picnic areas (−1.2 pp; −2.9 to 0.4) and nation gardens (−1.0 pp; −2.1 to 0.1). Women’s adjusted use remained lower by 3.5–4.8 pp for private gardens, parks and markets. Much larger differences persisted for village squares (−16.2 pp; −17.9 to −14.5) and worship-site courtyards (−36.3 pp; −38.1 to −34.4). Inclusion of worship-site courtyards consequently widened the sex difference in the all-outdoor composite.

### *3.7. Geographic Patterns Across Türkiye*

Participation varied substantially across Türkiye’s 12 NUTS-1 regions, but the geographical patterns differed between domains (Table 5; Figure 4). Weekly neighbor contact ranged from 61.9% in İstanbul to 83.0% in the East Black Sea. Cultural/leisure participation was highest in İstanbul (53.2%) and lowest in Southeast Anatolia (21.1%).

Standardization to a common national distribution of education, sex and age had different implications for the two outcomes (Figure 4A,B). Neighbor-contact estimates changed relatively little: İstanbul remained lowest at 62.6%, and the East Black Sea highest at 83.4%. For cultural/leisure participation, the difference between the highest and lowest regional probabilities narrowed from 32.1 to 21.6 pp. Standardized estimates were lower than crude prevalence in İstanbul, the other western regions and West Anatolia, but higher elsewhere. İstanbul nevertheless retained the highest standardized probability (49.5%), while Southeast Anatolia remained lowest (27.9%). Regional differences in population composition were therefore associated with part of the observed geographical variation in cultural/leisure participation, without fully accounting for the lower estimate in Southeast Anatolia.

**Table 5.** Weighted prevalence (%, 95% CI) of six participation domains among adults aged 65 years and over, by NUTS-1 region (post hoc exploratory).

| NUTS-1 region | $n$ | Weekly neighbor contact | Cultural/leisure participation | Organized civic participation | Worship-site courtyard use | Cultural-venue participation | Public open/community space |
| --- | --- | --- | --- | --- | --- | --- | --- |
| *West* | | | | | | | |
| TR1 İstanbul | 1,203 | 61.9 (58.6–65.0) | 53.2 (49.8–56.6) | 6.4 (5.1–8.0) | 37.8 (34.6–41.0) | 15.0 (12.8–17.4) | 73.9 (70.8–76.8) |
| TR2 West Marmara | 893 | 78.9 (75.3–82.1) | 42.8 (38.8–46.8) | 2.0 (1.2–3.2) | 27.1 (23.9–30.5) | 5.5 (4.0–7.7) | 72.7 (69.1–76.0) |
| TR3 Aegean | 1,552 | 74.5 (71.7–77.0) | 43.4 (40.4–46.4) | 6.4 (5.1–8.0) | 28.2 (25.8–30.7) | 9.2 (7.6–11.0) | 73.2 (70.7–75.6) |
| TR4 East Marmara | 1,165 | 76.2 (73.2–79.0) | 44.0 (40.5–47.5) | 5.6 (4.3–7.3) | 36.4 (33.5–39.4) | 3.9 (2.8–5.3) | 71.3 (68.2–74.1) |
| *Central–South* | | | | | | | |
| TR5 West Anatolia | 1,050 | 70.6 (67.2–73.8) | 46.5 (42.8–50.2) | 3.8 (2.8–5.2) | 28.9 (26.1–31.9) | 9.6 (7.7–11.9) | 73.3 (70.3–76.2) |
| TR6 Mediterranean | 1,247 | 74.8 (71.8–77.7) | 37.2 (34.0–40.6) | 3.9 (2.9–5.2) | 23.6 (21.1–26.2) | 6.2 (4.9–8.0) | 56.0 (52.8–59.3) |
| TR7 Central Anatolia | 757 | 76.3 (72.5–79.7) | 38.4 (34.3–42.7) | 2.9 (1.8–4.5) | 38.0 (34.3–41.8) | 4.4 (3.0–6.6) | 62.0 (57.9–65.9) |
| *Black Sea* | | | | | | | |

| NUTS-1 region | *n* | Weekly neighbor contact | Cultural/leisure participation | Organized civic participation | Worship-site courtyard use | Cultural-venue participation | Public open/community space |
| --- | --- | --- | --- | --- | --- | --- | --- |
| TR8 West Black Sea | 1,086 | 80.9 (78.0–83.6) | 41.3 (37.8–44.9) | 3.0 (2.0–4.4) | 44.8 (41.3–48.2) | 3.2 (2.1–4.8) | 68.2 (64.7–71.5) |
| TR9 East Black Sea | 765 | 83.0 (79.7–86.0) | 43.3 (39.3–47.4) | 1.8 (1.0–3.0) | 34.9 (31.4–38.7) | 3.5 (2.3–5.2) | 55.8 (51.8–59.8) |
| *East* | | | | | | | |
| TRA Northeast Anatolia | 503 | 73.8 (69.1–78.0) | 38.9 (34.0–44.0) | n.p. | 49.2 (44.4–54.0) | 3.6 (2.1–6.2) | 65.9 (61.2–70.3) |
| TRB Central East Anatolia | 689 | 81.3 (77.5–84.6) | 39.8 (35.4–44.5) | 1.4 (0.8–2.6) | 30.3 (26.4–34.4) | n.p. | 48.8 (44.4–53.3) |
| TRC Southeast Anatolia | 747 | 71.9 (67.8–75.7) | 21.1 (17.9–24.7) | n.p. | 31.9 (28.5–35.4) | n.p. | 57.2 (53.1–61.3) |
| **Türkiye** | **11,657** | **74.0 (72.9–75.0)** | **42.5 (41.4–43.6)** | **4.2 (3.8–4.7)** | **32.7 (31.7–33.7)** | **7.0 (6.5–7.7)** | **67.2 (66.1–68.2)** |

Approximate design-based 95% CIs (household clustering, logit scale). *n*, unweighted number of respondents, the base of the first three domains and of cultural-venue participation; worship-site courtyard use and public open/community-space use exclude respondents to whom the item(s) did not apply (national bases 10,992 and 11,275), and their regional bases are not shown, to prevent differencing. n.p., not published (fewer than 10 events or non-events). Regions are grouped by investigator-defined macro-region. No regional test was performed; regions are domains of one national sample.

The geographical distribution of place use also differed across settings (Figure 4C). Parks and other urban public spaces were used more frequently in İstanbul and western regions; park use reached 60.9% in İstanbul, compared with 42.2% nationally. Village squares and worship-site courtyards were more prominent in the Black Sea and north-eastern regions. Across the 12 regions, village-square use was inversely correlated with cultural-venue participation ($r = -0.62$). The all-outdoor composite was more strongly correlated with park use ($r = 0.79$) than with village-square use ($r = 0.14$). The outdoor composite excluding private gardens ranged from 68.3% in the West macro-region to 54.4% in the East.

Cultural-venue participation was lowest in the East and concentrated among the most educated respondents in every macro-region. Museum or archaeological-site visits ranged from 7.7% in the West to 1.8% in the East. Cinema or theater attendance met publication thresholds only in the West (4.2%) and Central–South (3.1%). Within the West, cultural-venue participation was 24.7% at L4 compared with 3.7% across L1–L3; corresponding values in the East were 7.5% and 1.0%. Organized civic participation showed a similar concentration at higher education levels in the two macro-regions with publishable estimates: 12.3% versus 3.2% in the West, and 12.1% versus 1.4% in Central–South.

Contextual responses also varied geographically. Chatting was identified as the main reason for visiting open areas by 8.8% of users in the West, compared with 24.3% in the Black Sea macro-region. Among non-users, health problems were the main reason for not visiting open areas for 44.7% in the West and 65.8% in the East. Across NUTS-1 regions, the proportion of older adults unable to leave home without assistance ranged from 17.1% to 32.8%.

### *3.8. Regional Education Gradients and Robustness*

The principal contrast between participation domains was also evident across all four investigator-defined macro-regions (Figure 2C,D). Adjusted L4 − L1 gaps in cultural/leisure participation ranged from +31.6 pp (24.4–38.8) in the East to +45.9 pp (40.3–51.4) in Central–South, compared with crude gaps ranging from +38.4 to +50.0 pp. The smaller adjusted gap in the East reflected a lower standardized probability at L4 (52.1%, compared with 66.4–67.6% in the other macro-regions), while L1 probabilities were more similar across regions (20.5–27.3%). Neighbor-contact education gaps were small or negative throughout, ranging from −10.2 to +0.1 pp. These descriptive patterns were not subjected to formal tests of regional heterogeneity.

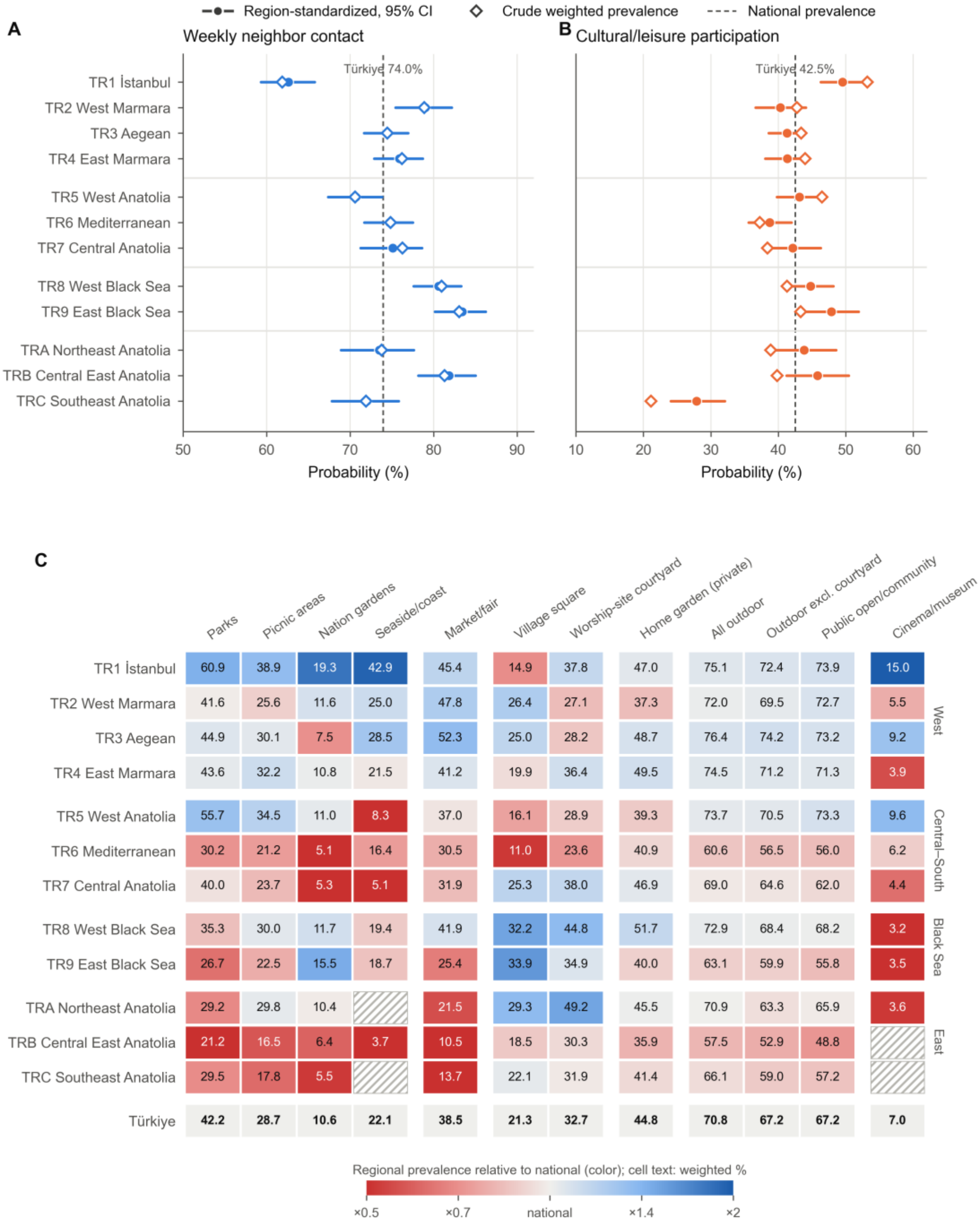

**Figure 4.** Regional participation patterns across the 12 NUTS-1 regions (post hoc exploratory analyses). (**A**,**B**) Crude survey-weighted prevalence (open diamonds) and region-standardized probabilities (filled circles), with approximate 95% confidence intervals obtained using household-cluster linearization. Standardized estimates use stored core-model coefficients and a common national covariate distribution without model refitting. Dashed lines indicate national prevalence. (**C**) Survey-weighted prevalence (%) of individual place categories and composites; “Home garden (private)” denotes the private garden. Color indicates the ratio to national prevalence on a logarithmic scale, truncated at one-half and twice the national value. Hatched cells indicate values withheld because of fewer than 10 events or non-events. Rows are organized by investigator-defined macro-region. No formal test of regional differences was performed.

Adjustment also substantially altered macro-regional education gradients in the two place-based outcomes (Figure 3C,D). For worship-site courtyard use, crude $L4 - L1$ gaps of +15.5 to +35.1 pp became adjusted gaps of $-6.7$ to +4.1 pp. For public open/community-space use, crude gaps of +34.1 to +45.5 pp were reduced to +17.2 to +25.1 pp. Thus, positive educational gradients in public open/community-space use persisted across macro-regions, whereas the crude courtyard gradients were largely absent after adjustment.

Sensitivity checks supported the numerical stability of the macro-regional estimates. Standardizing to each macro-region’s own population changed adjusted gaps by no more than 0.14 pp, and Firth-penalized estimates differed from maximum-likelihood estimates by at most 0.23 pp. Ratios of bootstrap to linearized standard errors ranged from 0.88 to 1.08. These checks addressed estimation stability but did not resolve the limitations arising from unavailable official sampling-unit and stratum identifiers.

## 4. Discussion

### *4.1. Principal Findings*

Educational inequality in later-life social participation cannot be understood adequately without distinguishing the activities in which older adults engage. In this nationally representative analysis of adults aged 65 years and over in Türkiye, cultural/leisure participation showed a substantial positive educational gradient, whereas weekly neighbor contact was less common at the highest education level than among those with no schooling who could not read or write. The difference between these gradients was large, persisted across sensitivity analyses and was also evident on the relative scale. Evidence that the gradients differed between women and men remained inconclusive under the prespecified familywise testing procedure. Exploratory analyses extended the central finding beyond participation domains: educational gradients differed markedly between outdoor and community settings, sometimes in opposing directions, while composite indicators concealed much of this variation. The cultural/leisure gradient remained substantial across all four macro-regions. Taken together, these findings suggest that the social and geographical contexts of participation are integral to understanding how educational inequality is expressed in later life.

### *4.2. Why Educational Gradients Differ Between Forms of Participation*

The contrast between cultural/leisure participation and neighbor contact is consistent with an important distinction between activities that draw on accumulated resources and relationships sustained through everyday proximity. Education is associated with income, occupational experience, cultural familiarity and opportunities developed over the life course. These advantages may facilitate activities requiring expenditure, travel, access to facilities or confidence in unfamiliar settings. Resource theories of participation and research on cultural stratification provide a basis for expecting such differences (Chan & Goldthorpe, 2005; Hank & Stuck, 2008; Notten et al., 2015; Wilson & Musick, 1997). Previous studies across Europe, North America and Latin America have similarly documented educational gradients in cultural, organizational and leisure activities, which, where informal sociability was also measured, were generally steeper than those in informal contact (Baeriswyl & Oris, 2023; Broese van Groenou & Deeg, 2010; Cornwell et al., 2008; Scherger et al., 2011; Sousa et al., 2021; Timonen et al., 2011). Descriptive evidence from Türkiye points in the same direction (Aile ve Toplum Hizmetleri Genel Müdürlüğü, 2019; Arun, 2017; Eurostat, 2026a, 2026b). The present study adds a direct national comparison on the absolute probability scale, establishing that the educational gradient in cultural/leisure participation is not simply larger than that in neighbor contact, but substantially different in direction.

The composition of the cultural/leisure outcome is important for interpreting this finding. Eating out and holidays contributed substantially to the overall gradient, indicating that the inequality was not confined to relatively uncommon activities such as museum visits or theater attendance. Cultural-venue participation nevertheless showed a particularly pronounced educational concentration, while organized civic participation was uncommon and concentrated among the most educated. These patterns are consistent with the broader relationship between educational resources and participation in organized or institutionally structured activities (Hank & Stuck, 2008; Topal et al., 2026; Wilson & Musick, 1997). They also caution against interpreting the cultural/leisure measure as a homogeneous behavioral category. Its components differ in cost, frequency, meaning and accessibility, even though their educational gradients were broadly aligned.

The attenuation observed after income adjustment offers further insight, but not a causal explanation. Adding equivalized household income reduced the cultural/leisure education gap from 41.6 to 26.5 pp, and additional adjustment for functional capacity and proxy interview status reduced it to 22.6 pp. These changes are compatible with the importance of economic resources and functional opportunities for activities beyond the home, as anticipated by resource and life-space perspectives (Hank & Stuck, 2008; Webber et al., 2010; Wilson & Musick, 1997). However, income and health may themselves be shaped by educational opportunities accumulated earlier in life. Their inclusion changes the association being estimated rather than isolating distinct causal pathways. The remaining gradient could reflect cultural resources, preferences, information, social networks or the geographical distribution of opportunities (Chan & Goldthorpe, 2005; Notten et al., 2015); the available data cannot distinguish these explanations. Nevertheless, modeling education and income separately advances the descriptive evidence beyond earlier Turkish analyses relying on composite socioeconomic classifications (Aile ve Toplum Hizmetleri Genel Müdürlüğü, 2019; Arun, 2017).

Neighbor contact presents a different picture. Its standardized probability was relatively stable across the three lower education levels and declined only at the highest. The inverse L4 − L1 gap persisted after further adjustment for income and functional capacity (−8.1 pp; Table 3, Panel C). This pattern is compatible with localist accounts, in which neighborhood relationships occupy a more central position in the social lives of people with fewer socioeconomic resources (Gesthuizen et al., 2008; Kalmijn, 2024). Earlier evidence has shown that lower-status residents may maintain frequent contact despite having smaller neighborhood networks (Campbell & Lee, 1992). Conversely, cumulative-resource accounts suggest that socially advantaged individuals may possess both local and geographically dispersed relationships (Cayouette-Remblière & Charmes, 2024). The present findings do not resolve this theoretical disagreement. They establish that greater educational attainment was not associated with more frequent neighbor contact in this population, but do not reveal whether highly educated respondents maintained larger networks, different forms of contact or more relationships beyond their immediate neighborhood.

The distinction is consequential because frequent contact is not equivalent to stronger social connectedness in every sense. Neighbor relationships may arise from longstanding routines, proximity or practical interdependence, whereas other forms of sociability may involve greater choice and mobility. Research in Ankara has found limited socioeconomic variation in satisfaction with neighbor relations (Görgün Baran et al., 2007), and qualitative evidence from East London illustrates the importance of familiar local settings for sustaining everyday contact (Dines et al., 2006). Opportunities extending beyond the neighborhood might also alter the relative importance of local relationships, although the present data do not allow this to be examined. Yet TYPA measures contact frequency, not network size, relationship quality, voluntariness or satisfaction. The inverse educational gradient should therefore not be interpreted as evidence that less-educated older adults necessarily possess greater social support or experience less loneliness. Its significance lies in demonstrating that informal neighborhood contact follows a different socioeconomic pattern from activities involving broader cultural and leisure opportunities.

### *4.3. Educational Gradients Across Places*

The place-specific findings extend the distinction between participation domains into the environments in which older adults spend their time. In the post hoc analyses, seaside settings and parks exhibited large positive educational gradients and village squares an inverse gradient, whereas in the prespecified exploratory analysis worship-site courtyards showed little adjusted educational difference overall. These contrasts suggest that inequalities in participation may depend not only on the type of activity but also on the setting in which opportunities are encountered. Environmental gerontology provides a useful interpretive framework: person–environment and life-space perspectives emphasize the relationship between individual capacities, available resources and the demands of accessing different environments (Webber et al., 2010). Research on mobility and participation likewise identifies transport, proximity, neighborhood conditions and access to facilities as potentially important (Levasseur et al., 2015). The observed gradients are compatible with these considerations, but they do not establish that differences in accessibility produced the inequalities.

The large positive gradients for coastal settings and parks merit particular attention. Visiting such places may involve travel, mobility, transport expenditure or access to suitable facilities, although the demands vary considerably by residence and local infrastructure. Evidence from England associates socioeconomic disadvantage and functional limitations with less frequent visits to natural environments (Boyd et al., 2018). However, another English analysis identified differences between types of natural environment, including similar adjusted probabilities of beach visits among the highest and lowest socioeconomic groups (Elliott et al., 2018). The Turkish findings should therefore not be interpreted as evidence of a universal educational gradient in green- or blue-space use. They may reflect the particular distribution of residential locations, transport options, recreational facilities and cultural practices in Türkiye. The smaller gradient observed for nation gardens than for parks reinforces the need to examine settings individually, although the survey cannot explain the difference.

Village squares offer a contrasting example. Their inverse adjusted educational gradient, together with greater use in the Black Sea and north-eastern regions, may reflect the distribution of settlements in which village squares exist as well as the social practices associated with them. Without urban/rural classification or settlement-level information, these possibilities cannot be separated. Village squares may provide opportunities for routine local encounters that require fewer economic resources than some recreational outings, resembling the locally embedded sociability captured by neighbor contact. Yet their use cannot automatically be equated with social interaction. A respondent may visit a square for practical purposes, companionship or reasons unrelated to either. The inverse ecological correlation between village-square use and cultural-venue participation across regions similarly describes contrasting geographical patterns rather than substitution between activities at the individual level.

Worship-site courtyards illustrate a different interpretive challenge. Their crude educational gradient was substantially reduced after adjustment for sex, age and region, while large adjusted sex differences persisted. These settings may serve religious, practical, recreational or social purposes, but the questionnaire records only their use as open spaces. It does not measure worship or religious practice, and presence cannot be assumed to indicate social engagement. More than half of courtyard users reported going mostly alone, while chatting was identified as the principal reason for open-area visits by a minority of respondents across regions. The comparatively small gradient in private-garden use also demonstrates why private and public settings should be distinguished. A garden attached to one’s residence represents a different form of environmental opportunity from a destination that must be reached outside the home, a distinction also recognized in research on visits to natural environments (Boyd et al., 2018).

These differences become less visible when places are aggregated. The original outdoor-use composite yielded an education gap of 13.8 pp, although its constituent settings included gradients ranging from −8.7 pp for village squares to +33.2 pp for seaside use. Excluding private gardens increased the composite gradient, while including worship-site courtyards widened the difference between women and men. Such changes do not imply that composite measures are inherently inappropriate. A broad indicator can describe the proportion of older adults using at least one outdoor setting, which is a legitimate population-level quantity. It cannot, however, establish whether different social groups have comparable access to, or use of, particular environments. The choice of constituent places therefore affects the inequality represented by the indicator.

A broader distinction emerges from the exploratory evidence. Public recreational and commercial settings tended to show positive educational gradients and greater use in western regions, whereas some traditional community spaces showed weak or inverse gradients and greater use in the Black Sea and north-eastern regions. This recalls Baeriswyl and Oris’s distinction between socially stratified and comparatively widespread forms of participation (Baeriswyl & Oris, 2023), although the present study extends that interpretation to physical settings rather than demonstrating equivalent categories of behavior. The distinction remains provisional. Establishing whether resource demands, settlement characteristics or social practices explain these patterns would require information on travel distance, frequency of visits, local availability, reasons for use and the social interactions occurring within each setting.

## *4.4. Sex and Gender*

The sex-specific findings require a distinction between numerical differences and confirmatory evidence of modification. Educational gaps were estimated to be more positive for cultural/leisure participation and more negative for neighbor contact among women than among men. Nevertheless, neither interaction contrast met the prespecified Holm-adjusted threshold, and the results were sensitive to modest changes in variance estimation. The appropriate conclusion is therefore that sex modification remains uncertain, not that educational gradients are equivalent between women and men. Supplementary joint tests provided some evidence of differences in the overall educational profiles, but they do not override the primary confirmatory decisions.

This uncertainty is theoretically meaningful. Resource substitution and resource multiplication offer competing expectations about whether education should matter more for individuals with fewer alternative resources or for those already advantaged (Ross et al., 2012; Ross & Mirowsky, 2006). Existing empirical tests of sex differences in educational gradients are limited and inconsistent (Çengelci Özekes, 2014; Vogelsang & Moorman, 2025; Zhong & Cheng, 2022). In the Turkish population studied here, historical inequalities in schooling further complicate interpretation. More than one-third of women had no schooling and could not read or write, while only 13.4% had completed lower-secondary education or higher. Women in the highest educational category therefore represented a comparatively selected group within their cohort. Differences between women and men at equivalent education levels may reflect distinct educational histories and social opportunities, rather than a single process of resource substitution or multiplication.

The place-specific results nevertheless revealed substantial differences in where women and men spent time outside the home. After adjustment, use of seaside settings, picnic areas and nation gardens differed little by sex, whereas village squares and worship-site courtyards remained markedly more common among men. This concentration of differences in particular community spaces accords with Turkish research describing men’s sociability in coffeehouses, mosques and associations and women’s more frequent engagement with neighbors, relatives and domestic settings (Aile ve Toplum Hizmetleri Genel Müdürlüğü, 2019; Doğanay, 2025; Sever, 2021). Observations from a south-eastern district town similarly identified squares, mosques and coffeehouses as prominent settings for men’s social encounters (Kanbir, 2026). Such studies provide contextual support for interpreting the geographical pattern, but cannot establish whether norms, perceived safety, preferences, opportunities or practical constraints account for the national differences. In courtyard use, men’s estimated educational gradient was negative, although the sex-stratified confidence interval included zero, while women’s use varied relatively little across education levels. These findings concern use of a physical setting and should not be interpreted as evidence about religiosity or religious participation.

### ***4.5. The Turkish Context***

The regional findings indicate that differences in population composition account statistically for part, but not all, of the geographical variation in later-life participation. Standardization for education, sex and age narrowed the regional range in cultural/leisure participation by approximately one-third. This is consistent with the strong educational gradient in that outcome and the uneven distribution of schooling across older populations. Nevertheless, Southeast Anatolia retained a substantially lower standardized probability than other regions, while İstanbul remained the region with the lowest neighbor-contact probability after adjustment. The persistence of these differences suggests that the measured demographic composition does not fully describe the geographical pattern. Potential explanations include differences in household resources, settlement structure, transport, venue availability, costs and established social practices, but the regional analyses do not identify their relative contributions. Income was not included in the regional standardization, and several other relevant characteristics were unavailable.

These findings should also be considered in relation to the geographical organization of everyday life in Türkiye. Previous research has emphasized the importance of settlement size, rural or urban residence and local social environments for older adults’ activities (Çengelci Özekes, 2014; Doğanay, 2025; Yılmaz et al., 2025). The present analysis identified regional differences in the use of public recreational settings, traditional community spaces and private gardens, alongside substantial variation in the proportion of older adults unable to leave home without assistance. Such patterns underline the difficulty of separating environmental opportunity from individual capacity and preference in measures of observed place use. An unused setting may be unavailable, inaccessible, unattractive or simply irrelevant to an individual’s routines. The undefined “not applicable” response category provides only limited information about these possibilities.

Importantly, the educational contrast between cultural/leisure participation and neighbor contact was evident in every investigator-defined macro-region. Cultural/leisure education gaps remained large even where overall participation was comparatively low. The smaller adjusted gap in the East was associated with lower participation among its most educated older adults, rather than a markedly different probability among those at the lowest education level. This is a descriptive observation: confidence intervals were relatively wide, and regional heterogeneity was not formally tested. Likewise, adjustment largely removed the crude macro-regional educational gradients in worship-site courtyard use, whereas positive gradients in public open/community-space use persisted. These findings suggest that national educational inequalities are not simply an artifact of differences between broad regions, while leaving open how local environments and social circumstances contribute within them.

The strong cohort differences in schooling also have implications for future interpretation. As cohorts with different educational histories enter older age, the distribution of qualifications and the social meaning of educational categories may change. Greater educational attainment could coincide with changing patterns of mobility, cultural engagement and neighborhood relationships, but the direction of these changes cannot be inferred from the present cross-sectional survey. Longitudinal or repeated cross-sectional evidence would be required to distinguish population change from aging and cohort replacement.

### ***4.6. Implications for Healthy-Aging Measurement and Policy***

The principal implication for healthy-aging monitoring is that social participation should be represented through distinguishable domains rather than treated exclusively as a single population characteristic. Informal neighbor contact, cultural/leisure activities, organized civic participation and use of particular community settings describe different opportunities and relationships. Reporting standardized absolute differences alongside prevalence would make it possible to compare the magnitude and direction of educational inequalities across these outcomes. A summary measure may remain useful for describing overall activity, but it should not replace information about its constituent domains or settings.

The exploratory findings also indicate the value of improving how participation environments are measured. Future TYPA surveys could record visit frequency, distance or travel time, urban/rural residence, settlement characteristics and reasons for using particular places. Including environments absent from the current questionnaire, such as forests, lakes and rivers, highland pastures, coffeehouses and senior centers, would provide a fuller account of the settings relevant to older adults in Türkiye. Distinguishing recreational visits from routine social encounters, and documenting whether visits involve interaction with others, would strengthen the interpretation of place-based indicators. Access to official sampling-unit and stratum identifiers would additionally improve the reliability of uncertainty estimation.

For policy, the large educational gradients in cultural/leisure participation and several public recreational settings identify areas where inequalities warrant closer examination. They do not establish that particular interventions would reduce those inequalities. Economic resources, transport, physical accessibility and the geographical distribution of facilities are plausible considerations, but their contributions require direct investigation. Functional limitations are also relevant: health problems were frequently reported as reasons for avoiding open areas, and substantial proportions of older adults across regions could not leave home unaided. Evidence on environmental accessibility and mobility supports attention to safe routes and reachable local facilities (Levasseur et al., 2015). Monitoring participation jointly by activity, place and functional ability could help identify where opportunities appear most unevenly distributed. Determining which interventions are effective would require designs capable of evaluating changes in access and participation.

### *4.7. Implications for Gerontological Social Work Practice and Policy*

For gerontological social work, the central finding cautions against treating any single form of social contact as evidence of social inclusion. Older adults with less schooling were more likely than the most educated to have weekly contact with neighbors, yet far less likely to take part in cultural/leisure activities. An assessment that records only neighborhood contact could therefore describe an older person as socially engaged while missing exclusion from activities that may require greater resources. Assessment in practice could distinguish informal local contact from cultural/leisure participation and organized civic activity, and could record the settings in which each takes place.

The exploratory place-specific findings suggest a second implication for community-based practice. Educational gradients were large and positive for seaside areas and parks but negative for village squares, while the crude gradient in worship-site courtyard use was substantially reduced after adjustment. Programs delivered mainly through recreational or cultural venues may therefore reach more educated older adults more readily. Practitioners planning outreach could consider where older adults with less schooling already gather, rather than assuming that the availability of a facility ensures its equal use. Apart from the prespecified worship-site courtyard analysis, these place-specific findings are post hoc and exploratory. They show where use differs by education, not why: the study did not measure accessibility barriers or preferences, and it did not evaluate any intervention.

Place-specific patterns are also relevant to age-friendly services and local policy. The cultural/leisure gap remained large in every macro-region, while the settings older adults used differed between regions: parks were more prominent in İstanbul and western regions, and village squares and worship-site courtyards in the Black Sea and north-eastern regions. Health problems were the main reason for not visiting open areas for 44.7% of non-users in the West and 65.8% in the East, and between 17.1% and 32.8% of older adults across NUTS-1 regions could not leave home without assistance. Local age-friendly planning may therefore benefit from examining which groups use which settings, alongside functional limitations, rather than relying on aggregate participation rates. Social workers who contribute to local needs assessments could bring this differentiated view to service planning.

For social work research and education, the findings support measures of participation that separate domains and settings and that report absolute differences between groups. In social work education, the contrast between neighbor contact and cultural/leisure participation offers a concrete example of why a single indicator can misrepresent an older person’s social participation. The findings do not show that any intervention would reduce these inequalities. Evaluations of community engagement strategies, with longitudinal designs and direct measures of access, would be needed to determine whether targeted outreach changes participation among older adults with less schooling.

### *4.8. Strengths and Limitations*

The study draws on a large national survey with weights supporting national and regional estimation. Its principal strengths include prespecified hypotheses, explicit familywise error control and direct comparisons of standardized absolute probability differences across outcomes measured in the same respondents. Extensive sensitivity analyses and independent reproduction of the confirmatory estimates strengthen confidence in the analytical implementation. Separating confirmatory, supplementary and post hoc analyses, together with consistent disclosure-control procedures, also supports transparent interpretation.

Several limitations affect the substantive conclusions. First, the cross-sectional design permits identification of associations but not causal relationships. Age-related profiles may reflect cohort differences as well as aging (Ang, 2019; Augustsson et al., 2025), while health, participation and later-life socioeconomic circumstances may influence one another. The survey excludes institutional residents, and differential survival by education may affect the composition of older age groups. The highest education category combines lower-secondary through tertiary attainment and includes 32.5% of men but only 13.4% of women. Consequently, the $\text{L4} - \text{L1}$ comparison spans a highly unequal educational distribution and cannot reveal differences within L4. Later-life residence may also be associated with earlier educational opportunities, including through migration; adjusting for region may therefore remove part of the education-associated variation of substantive interest.

Second, uncertainty estimates are approximate because official primary sampling-unit and stratum identifiers were unavailable. Household-level clustering does not reproduce the survey’s first-stage sampling structure. Reconstructed groups resembling the documented blocks increased confirmatory standard errors by 2–16%, but their correspondence to official sampling units could not be verified. Regional and macro-regional estimates were not subjected to the same alternative-clustering checks. Stratification and calibration may offset some effects of clustering, making the net difference from official-design variance estimates uncertain. This limitation is particularly consequential for H3, whose adjusted $p$ values were close to the confirmatory threshold. Alternative variance specifications yielded Holm-adjusted $p$ values above 0.05, although Monte Carlo variation and other sensitivity specifications affected the precise values. Unweighted analyses also changed the estimated sex differences in education gaps to $-5.8$ and +9.2 pp for neighbor contact and cultural/leisure participation, respectively. These considerations reinforce the need to interpret sex modification cautiously.

Third, the participation measures capture different behaviors and reference periods. Information was reported directly or, for 11.6% of respondents, by a proxy. Restriction to self-respondents produced similar results, but proxy reporting and functional limitations remain difficult to disentangle. Eating out contributes heavily to the cultural/leisure composite, and the questionnaire does not define “holiday”. Civic participation and cultural-venue attendance were uncommon, producing sparse or suppressed estimates in lower education categories and restricting cultural-venue analyses to descriptive reporting. The neighbor-contact item measures frequency without assessing network size, relationship quality or perceived social support. Place-use items do not consistently identify visit frequency, travel distance, companions, reasons for use or social interaction. The undefined “not applicable” category further complicates interpretation, and several potentially important community settings were not covered (Section 2.3).

Finally, the geographical resolution of the data limits environmental interpretation. Residence was identified only at NUTS-1 level, without urban/rural classification, province, settlement type or neighborhood characteristics. The four macro-regions were investigator-defined rather than official geographical or sampling units. Regional heterogeneity was not formally tested, and correlations across 12 regions are ecological descriptions that cannot establish individual-level relationships. Place-specific and regional analyses, including their environmental-gerontology interpretation, were developed after the confirmatory results were known. Place models did not include functional-capacity adjustment, and exploratory comparisons were not controlled for multiplicity. Accordingly, apart from the confirmatory H3 tests, place-specific, composite, regional, macro-regional and sex-specific findings, including the prespecified exploratory courtyard analyses, should be regarded as descriptive or hypothesis-generating rather than confirmatory evidence.

The central finding is nevertheless supported by the prespecified analysis and its sensitivity checks: educational inequality in later-life participation differs substantially between cultural/leisure activities and routine neighbor contact. The exploratory evidence suggests that a similarly differentiated approach to community settings may be valuable, while identifying questions about accessibility, local social practices and environmental opportunity that remain to be tested.

## 5. Conclusions

Educational inequalities in later-life social participation in Türkiye are strongly dependent on the form of participation examined. Cultural/leisure activities exhibited a substantial positive educational gradient across the country, whereas weekly neighbor contact was comparatively stable across lower education levels and less frequent among the most educated. This contrast demonstrates why participation cannot be adequately represented by a single measure of social engagement. Evidence that educational gradients differed between women and men remained inconclusive after adjustment for multiple testing.

Exploratory analyses further indicated that inequalities differ across the environments in which older adults spend time. Large positive educational gradients in several recreational and commercial settings contrasted with weaker or inverse gradients in some traditional community spaces, differences that were obscured by composite outdoor-use indicators. Although participation levels varied geographically, substantial cultural/leisure education gaps persisted within every macro-region. These findings do not establish the mechanisms underlying the observed inequalities, but they identify the importance of examining activities and settings together.

Healthy-aging surveillance should therefore distinguish informal sociability, cultural/leisure engagement, organized participation and the use of specific community environments. Reporting comparable, population-standardized absolute differences would make inequalities across these domains more visible and provide a stronger descriptive basis for investigating how resources, functional capacity and local opportunities shape participation in later life. For gerontological social work, the same distinction suggests that assessments of older adults’ social participation, and community engagement strategies designed to support it, should consider which activities and settings are involved rather than relying on a single indicator of engagement.

## Acknowledgments

The authors thank the Turkish Statistical Institute (TÜİK) for providing access to the TYPA 2023 microdata. The analyses, findings and interpretations presented in this article are solely those of the authors.

## Author Contributions

Conceptualization, N.E.B. and O.K.; methodology, O.K. and N.E.B.; software, O.K.; validation, O.K.; formal analysis, O.K.; investigation, N.E.B. and O.K.; data curation, O.K.; writing—original draft preparation, O.K. and N.E.B.; writing—review and editing, N.E.B. and O.K.; visualization, O.K.; supervision, N.E.B.; project administration, N.E.B. All authors have read and agreed to the published version of the manuscript.

## Funding

This research received no external funding.

## Disclosure Statement

The authors report there are no competing interests to declare.

## Declaration of Generative AI Use

During the preparation of this manuscript, the authors used Claude (Anthropic; Claude Opus 5.5, accessed through Claude Code) for the purposes described in Section 2.13. The authors have reviewed and edited the output and take full responsibility for the content of this publication.

## Data Availability Statement

Restrictions apply to the availability of the data analyzed in this study. The TYPA 2023 microdata were obtained from the Turkish Statistical Institute (TÜİK) and may be made available to approved researchers upon application to TÜİK, subject to its data-access conditions (Turkish Statistical Institute, 2024b). The authors are not authorized to redistribute the microdata. The analysis code is not publicly available.

# Appendix: Abbreviations

| | |
| --- | --- |
| ADL | Activities of daily living |
| AI | Artificial intelligence |
| CI | Confidence interval |
| CL | Cultural/leisure participation (in equations) |
| CSO | Civil-society organization |
| DiD | Difference-in-differences |
| IQR | Interquartile range |
| NC | Weekly neighbor contact (in equations) |
| NUTS | Nomenclature of Territorial Units for Statistics |
| OECD | Organisation for Economic Co-operation and Development |
| pp | Percentage points |
| SAGER | Sex and Gender Equity in Research |
| SD | Standard deviation |
| SE | Standard error |
| STROBE | Strengthening the Reporting of Observational Studies in Epidemiology |
| TL | Turkish lira |
| TÜİK | Türkiye İstatistik Kurumu (Turkish Statistical Institute) |
| TYPA | Türkiye Yaşlı Profili Araştırması (Türkiye Older Persons Profile Survey) |